\documentclass{article}
\usepackage{amsmath}
\usepackage{amsfonts}
\usepackage{amssymb}
\usepackage{amsthm}
\usepackage{mathtools}
\usepackage{mathrsfs}
\usepackage{tikz,ytableau}
\usetikzlibrary{arrows}
\usepackage[letterpaper,top=2cm,bottom=2cm,left=3cm,right=3cm,marginparwidth=1.75cm]{geometry}

\usepackage[normalem]{ulem}

\usepackage[colorlinks=true, allcolors=blue]{hyperref}
\usepackage[font=footnotesize,labelfont=bf]{caption}
\usepackage{bm}
\usepackage[noadjust]{cite}
\usepackage{adjustbox}

\newtheorem{theorem}{Theorem}[section]
\newtheorem{corollary}[theorem]{Corollary}
\newtheorem{lemma}[theorem]{Lemma}
\newtheorem{proposition}[theorem]{Proposition}

\theoremstyle{remark}
\newtheorem{definition}[theorem]{Definition}
\newtheorem{remark}[theorem]{Remark}
\newtheorem{example}[theorem]{Example}

\title{
Exactly computing block restricted isometry constants \\ with Young tableaux
}
\author{
Joseph W.\ Iverson\thanks{Department of Mathematics, Iowa State University, Ames, IA}
\and
Joe Miller\footnotemark[1]}
\date{}

\begin{document}

\maketitle

\begin{abstract}
We use representations of the symmetric group to construct subspace ensembles, and then we prove they have the block restricted isometry property by computing their restricted isometry constants exactly.
This is possible in part because the subspace ensemble is totally symmetric, so that up to a unitary there is only one subset of each cardinality.
For each of those subsets, we find the relevant eigenvalues with Young--Jucys--Murphy theory, which describes spectral information in terms of Young tableaux.
An infinite subfamily of our construction has restricted isometry constants smaller than anything block coherence / Gershgorin estimates could certify for ensembles with the same parameters as ours.
\end{abstract}

\section{Introduction}

Let $\mathcal{W}$ be a sequence of $n$ subspaces with rank $r\geq 1$ in $\mathbb{R}^d$, and select orthonormal bases to form the columns of corresponding isometries $\Phi_1,\ldots,\Phi_n \in \mathbb{R}^{d \times r}$.
Informally, we say $\mathcal{W}$ has the \textbf{block restricted isometry property} (block RIP) if the \textbf{fusion synthesis matrix}
\[
\Phi:=\left[ \begin{array}{ccc} \Phi_1 & \cdots & \Phi_n \end{array} \right] \in (\mathbb{R}^{d \times r})^{1 \times n} \cong \mathbb{R}^{d \times rn}
\]
is nearly an isometry when restricted to the set of block sparse vectors in $(\mathbb{R}^r)^n \cong \mathbb{R}^{rn}$.
Formally, we say $\mathcal{W}$ has \textbf{$(k,\delta)$-RIP} for some $k \in [n]:=\{1,\ldots,n\}$ and $\delta \geq 0$ if
\begin{equation}
\label{eq: delta}
(1-\delta)\|x\|^2
\leq \| \Phi x \|^2
\leq (1+\delta) \|x\|^2
\end{equation}
for every $x = [x_i]_{i=1}^n \in (\mathbb{R}^r)^n$ that is \textbf{block $k$-sparse}, meaning $x_i \neq 0$ for at most $k$ values of $i \in [n]$.

Block RIP is useful for block compressed sensing~\cite{Tropp:04,EldarKB:10,CalderbankTX:15,EldarM:09}.
Random subspaces have block RIP with high probability~\cite{CandesT:05,BaraniukDDW:08,EldarM:09,AyazDR:16}, but it can be hard to tell if a given draw is unlucky; indeed, certifying RIP is known to be NP-hard~\cite{BandeiraDMS:13}.
Here, we consider the \textit{deterministic block RIP} problem, which asks to explicitly construct $\mathcal{W}$ that has $(k,\delta)$-RIP for large $k$ and small $\delta$~\cite{BodmannCC:12,Tao:07,BandeiraFMW:13}.
It can be helpful to separate this problem into two tasks: first construct $\mathcal{W}$, and then prove it has block RIP.
In this paper, we contribute a new technique for each task.\footnote{The authors found the main results in this paper before AI was good at math, and they wrote the paper themselves. They only used AI for a few minor tasks, as detailed in Section~\ref{sec: AI}.}
The second task is the hard part: for every possible supporting set $K \subseteq [n]$ of cardinality $k$, we have to control the restriction of $\Phi$ to the space of vectors supported on $K$.
Each restriction wants a spectral computation, as detailed below, and the literature contains several techniques for estimating all those eigenvalues simultaneously.
In our new technique, we do not just estimate the eigenvalues; we compute them \textit{exactly}.

This is possible largely because of the way we construct our subspaces.
We start with a unitary representation of the symmetric group, find the images of some involutions, and average each image with identity to make an orthogonal projection.
Those projections describe a sequence of subspaces, i.e., the 1-eigenspaces of the images.
For certain choices of the representation, that sequence forms a \textbf{tight fusion frame}, meaning the projections add up to a nonzero multiple of identity.
We work with a \textit{Naimark complement} for that tight fusion frame, as defined in Section~\ref{sec: explicit RIP}.
Both the original subspace sequence and its Naimark complement (in the tight case) turn out to be \textbf{totally symmetric}: for every desired permutation, there exists a unitary that shuffles the subspaces accordingly.
This substantially reduces the difficulty of certifying block RIP: since unitaries don't affect eigenvalues, it suffices to analyze one subset for each cardinality.
(Leveraging total symmetry like this was suggested in~\cite{FickusIJM:24,FickusGLI:25}.)

Our construction is unusual because subspaces first arise from orthogonal projections, while most other constructions begin with either the fusion synthesis matrix $\Phi$ or the \textbf{fusion Gram matrix} $G=\Phi^\top \Phi$.
Our approach is akin to the theory of reflection groups~\cite{Humphreys:90}, which associates involutions in a group with reflections across hyperplanes.

To certify block RIP, we take advantage of the theory of Young--Jucys--Murphy elements in the representation theory of the symmetric groups.
This theory provides complete spectral information about certain sums of images of transpositions.
The spectral information is described in terms of \textit{Young tableaux}.
We analyze those tableaux to exactly compute the extreme eigenvalues of any sum of our orthogonal projections, and we use those eigenvalues to certify block~RIP.

To be more precise, let $\mathcal{W}$ be as above.
Fixing $k \in [n]$, the (block) \textbf{restricted isometry constant} $\delta_k(\mathcal{W})$ is the smallest $\delta \geq 0$ such that $\mathcal{W}$ has $(k,\delta)$-RIP.
The smaller $\delta_k(\mathcal{W})$, the better.
To describe it in terms of eigenvalues, choose any $K \subseteq [n]$ with $|K|=k$ and consider the \textbf{partial fusion synthesis matrix} that keeps only the isometries from $K$, namely,
$\Phi_K \in (\mathbb{R}^{d \times r})^{1 \times K} \cong \mathbb{R}^{d \times rk}$ with $(\Phi_K)_{1,j} = \Phi_j$.
The \textbf{partial frame operator} $\Phi_K\Phi_K^\top = \sum_{j \in K} \Phi_j \Phi_j^\top$ is the sum of the orthogonal projections from $K$.
Multiplying the other way gives the \textbf{partial fusion Gram matrix} $G_K := \Phi_K^\top \Phi_K \in (\mathbb{R}^{r \times r})^{K \times K} \cong \mathbb{R}^{r|K| \times r|K|}$ with blocks $(G_K)_{i,j} = \Phi_i^\top \Phi_j$.

\begin{proposition}
\label{prop: deltak}
In the notation above, 
\[
\delta_k(\mathcal{W})
= \max\{ \rho(G_K - I) : K \subseteq [n], |K| = k\},
\]
where $\rho(G_K - I) = \max\{ 1-\lambda_{\min}(G_K), \lambda_{\max}(G_K) - 1\}$ denotes spectral radius.
\end{proposition}

This is essentially contained in~\cite{AlexeevCM:12,EldarM:09}; see the appendix for a detailed proof.
Here is how we apply it.
For our original projections that come from a representation of the symmetric group, Young--Jucys--Murphy analysis yields the extreme eigenvalues of any partial fusion frame operator.
The corresponding partial fusion Gram matrix has the same eigenvalues, with the possible exception of zero (which turns out not to affect the spectral radius).
In the case of a tight fusion frame, passing to a Naimark complement amounts to taking a certain linear combination of each partial fusion Gram matrix with  identity.
This gives us enough spectral information to apply Proposition~\ref{prop: deltak} and find the exact restricted isometry constants of the Naimark complement.

To reiterate, our main contributions are the novel techniques described above.
The subspaces themselves are not the best for compressed sensing applications.
Their most troubling feature is that $\tfrac{nr}{d} \to 1$ for any infinite family of cases.
In other words, compression evaporates in the limit.
Furthermore, our parameters $d$ and $r$ grow very quickly with $n$, so there are only a handful of times when our subspaces can even fit in a computer.
(Those cases are enumerated in Table~\ref{tbl: random} and the ones with $n \leq 9$ are given as ancillary files with the arXiv version of this paper.)
The reader who wants the best current results on deterministic RIP can consult K\"{u}mmerle and Mixon~\cite{KummerleM:26}, which recently improved on Bourgain, et~al.~\cite{BourgainDFKK:11}.

Much like those two papers, our construction outperforms estimates based on the \textbf{block coherence}
\[
\mu(\mathcal{W}) := \max_{i \neq j} \big\| \Phi_i^\top \Phi_j \big\|_{\text{op}}.
\]
A block-matrix version of Gershgorin's theorem~\cite{Tretter:08} gives $\rho(G_K-I) \leq (|K|-1)\mu(\mathcal{W})$, so that
\begin{equation}
\label{eq: Gershgorin}
\delta_k(\mathcal{W}) \leq (k-1)\mu(\mathcal{W})
\qquad
\forall k \in [n].
\end{equation}
A common approach to deterministic block RIP is to shrink the upper bound in~\eqref{eq: Gershgorin} by constructing subspaces with small block coherence.
However, that game can only go so far because the block coherence can only get so small.
For example, the \textit{Welch bound}~\cite{CalderbankTX:15,Welch:74} says that when $nr\geq d$,
\begin{equation}
\label{eq: Welch}
\mu(\mathcal{W}) \geq \sqrt{ \frac{nr-d}{d(n-1)} }
=\sqrt{ \frac{\tfrac{r}{d}-\tfrac{1}{n}}{1-\tfrac{1}{n}} },
\end{equation}
a bound which is itself hard to achieve.
For infinitely many instances of our construction, we outperform the best-case Gershgorin estimates by proving that
\[
\delta_k(\mathcal{W}) < (k-1) \sqrt{ \frac{\tfrac{r}{d}-\tfrac{1}{n}}{1-\tfrac{1}{n}} }
\]
for moderately large $k$.

To measure our improvement, consider another quantity.
Where the restricted isometry constants fix $k$ and minimize $\delta$, we could instead fix $\delta>0$ and maximize $k$ to define a \textbf{block sparsity limit} 
\begin{equation}
\label{eq: sparsity limit}
k_\delta(\mathcal{W}) := \max\bigl\{ k : \mathcal{W} \text{ has }(k,\varepsilon)\text{-RIP for some } \varepsilon < \delta \bigr\}
=\max\bigl\{ k : \delta_k(\mathcal{W}) < \delta \bigr\}.
\end{equation}
(This terminology and notation are our own.)
Block sparsity limits matter in compressed sensing applications because
many techniques have a threshold $\delta < 1$ for which recovery of $k$-block sparse signals is guaranteed when $2k \leq k_{\delta}(\mathcal{W})$, as summarized in the introduction of~\cite{WenZZLT:19}.
The bigger $k_{\delta}(\mathcal{W})$, the better.
The Gershgorin bound~\eqref{eq: Gershgorin} says
\begin{equation}
\label{eq: Gershgorin lower}
k_\delta(\mathcal{W}) \geq \min\biggl\{\biggl \lceil \frac{\delta}{\mu(\mathcal{W})} \biggr \rceil, \, n \biggr\},
\end{equation}
which is similarly limited by Welch~\eqref{eq: Welch}.
For infinitely many cases of our construction, we show $k_\delta(\mathcal{W})$ beats the best-case scenario for this lower bound by roughly a factor of $\sqrt{2}$.
(A constant factor of improvement  turns out to be the best possible in this regime.
See Remark~\ref{rem: bottleneck} for details.)

In the next section, we briefly recall the irreducible representations of the symmetric groups, and then we construct subspace ensembles from those representations.
We also find the parameters $d,r,n$ of the subspace ensembles and determine when they form tight fusion frames.
In Section~\ref{sec: explicit RIP}, we give our main result that exactly computes the restricted isometry constants of a Naimark complement.
We conclude in Section~\ref{sec: comparison} by comparing our results with coherence approaches and with random constructions.

\section{Subspace ensembles from integer partitions}
\label{sec: subspaces of a partition}

In this section, we detail our construction of subspaces from a representation of the symmetric group.

\subsection{Background: Symmetric group representations from integer partitions}

We begin by recalling how irreducible representations of the symmetric group are given by integer partitions, as in~\cite{CeccheriniSST:10}.
Later in the paper, we will give further background when it becomes necessary.
To match our use case, we describe irreducible representations of $S_{n+1}$, where $n \geq 1$.
Throughout, we follow the convention that elements of the symmetric group multiply by applying permutations on the right first, so that $(1\, 2)(1\, 3) = (1\, 3\, 2)$.
(A warning: GAP~\cite{GAP} uses the opposite convention. 
Fortunately, the resulting groups are isomorphic via $\sigma \mapsto \sigma^{-1}$.)

\begin{figure}
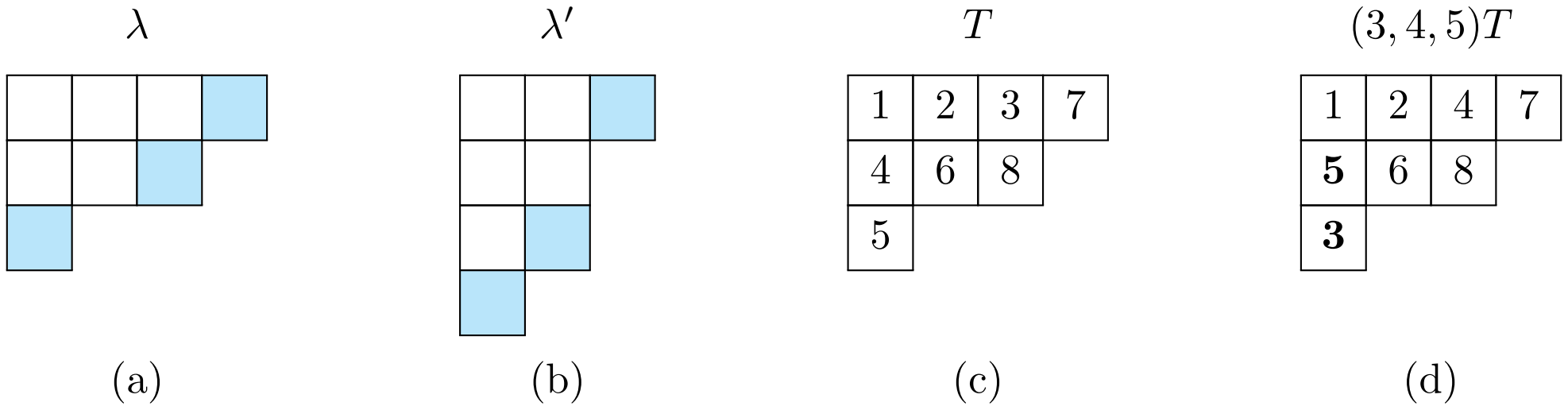

\centering
\begin{tabular}{cccc}
$\lambda$
\hspace{30 pt}
&
$\lambda'$
\hspace{30 pt}
&
$T$
\hspace{30 pt}
&
$(3,4,5)T$
\\ [5pt]

\begin{ytableau}
~&~&~&*(cyan!25)~ \\
~&~&*(cyan!25)~ \\
*(cyan!25)~ \\
\end{ytableau}
\hspace{30pt}
& 
\begin{ytableau}
~&~&*(cyan!25)~ \\
~&~ \\
~&*(cyan!25)~ \\
*(cyan!25)~ \\
\end{ytableau} 
\hspace{30pt}
& 
\begin{ytableau}
1 & 2 & 3 & 7 \\
4 & 6 & 8 \\
5 \\
\end{ytableau}
\hspace{30pt}
& 
\begin{ytableau}
1 & 2 & 4 & 7 \\
\mathbf{5} & 6 & 8 \\
\mathbf{3} \\
\end{ytableau}
\\ [48pt]

(a)
\hspace{30 pt}
&
(b)
\hspace{30 pt}
&
(c)
\hspace{30 pt}
&
(d)

\end{tabular}
\caption{
(a) The Young diagram of $\lambda = (4,3,1)$. 
Shown in blue are its \textit{removable boxes}, as in the proof of Theorem~\ref{thm: tight iff rectangle}.
(b) The Young diagram of the transpose partition $\lambda' = (3,2,2,1)$.
(c) A standard tableau with shape~$\lambda$.
Here, for example, the numbers~6 and~7 have respective contents $c_T(6)=0$ and $c_T(7)=3$, so the axial distance from $6$ to $7$ in $T$ is $D_T(6,7)=-3$.
(d)
The image of $T$ under the permutation $(3,4,5)$.
This tableau is not standard because the numbers in its first column fail to increase from top to bottom, as shown in bold.
}
\label{fig: transpose}
\end{figure}

A \textbf{partition} of $n+1$ is a weakly decreasing (i.e., nonincreasing) sequence of nonnegative integers that add up to $n+1$.
The notation $\lambda \vdash (n+1)$ means that $\lambda$ is such a partition.
Superscripts indicate repeated entries in a partition; for instance, $(3^2,1)=(3,3,1)$ and $3^2 = (3,3)$.
Trailing zeros don't matter; for instance, $(3^2,0)=(3,3,0)=(3,3)$.
Each $\lambda \vdash (n+1)$ determines an irreducible representation of $S_{n+1}$.
To explain how, we need a few more notions.
A partition can be graphically depicted by a \textbf{Young diagram} like in Figure~\ref{fig: transpose}, which also illustrates the following notions.
A \textbf{tableau} with shape $\lambda$ fills the boxes of the Young diagram for $\lambda$ with the numbers $1,\ldots,n+1$, with each number appearing in exactly one box.
We use matrix notation to indicate the entries of a tableau $T$, so that $T_{i,j}$ is the number in box $(i,j)$, where the first row is at the top and the first column is on the left.
A tableau is called \textbf{standard} if its entries increase from left to right and from top to bottom.
The set of all standard tableaux with shape $\lambda$ is called $\operatorname{Tab}(\lambda)$.
The \textbf{content} of $k \in [n+1]$ in a tableau $T$ is the superdiagonal $c_T(k)$ on which $k$ lies in $T$; that is, $c_T(k)=j-i$ when $T_{i,j} = k$.
Here, positive superdiagonals are above the main diagonal and negative superdiagonals are below.
The \textbf{axial distance} from $k$ to $j$ in $T$ is the difference of their respective superdiagonals:
\[
D_T(k,j) = c_T(k)-c_T(j).
\]
Elements of $S_{n+1}$ permute tableaux in the obvious way: given $\sigma \in S_{n+1}$ and a tableau $T$, $\sigma T$ is the tableau with entries $(\sigma T)_{i,j}=\sigma (T_{i,j})$.

With this terminology, each $\lambda \vdash (n+1)$ determines an irreducible unitary representation $\pi_\lambda$ on the real Hilbert space $\mathbb{R}^{\operatorname{Tab}(\lambda)}$, which has one standard basis vector $e_T$ for each standard tableau with shape $\lambda$.
Specifically, Theorem~3.4.4 in~\cite{CeccheriniSST:10} gives
\begin{equation}
\label{eq: Youngs orthogonal form}
\pi_\lambda(j,j+1) e_T = \tfrac{1}{D_T(j+1,j)} e_T + \sqrt{ 1 - \tfrac{1}{D_T(j+1,j)^2}} e_{(j,j+1)T}
\qquad
\forall j \in [n],
\end{equation}
where $(j,j+1)T$ fails to be standard precisely when the coefficient on $e_{(j,j+1)T}$ vanishes.
This formula completely determines $\pi_\lambda$ since $S_{n+1}$ is generated by the adjacent transpositions $(j,j+1)$ for $j \in [n]$.

\subsection{Subspace ensembles from symmetric group representations}

For any partition $\lambda \vdash (n+1)$ and any involution $\sigma \in S_{n+1}$, the image $\pi_\lambda(\sigma)$ is symmetric and squares to identity.
Consequently, averaging with identity produces an orthogonal projection $\tfrac{1}{2} \big[\pi_\lambda(\sigma) + I\big]$,
namely, orthogonal projection onto the 1-eigenspace of $\pi_\lambda(\sigma)$.
Below, we collect many such projections to form a subspace ensemble.

\begin{definition}
\label{defn: involution construction}
Let $\lambda$ be a partition of $n+1$.
For each $j \in [n]$, consider the orthogonal projection 
\[
P_j^\lambda := \tfrac{1}{2} \big[\pi_\lambda(j, \, n+1) + I\big].
\]
We denote $\mathcal{W}_\lambda:= \{ \operatorname{im} P_j^\lambda \}_{j\in [n]}$ for the corresponding sequence of subspaces in $\mathbb{R}^{\operatorname{Tab}(\lambda)}$.
\end{definition}

\begin{remark}
\label{rem: transpose}

One might also consider the projections $\tfrac{1}{2} \big[-\pi_\lambda(j, \, n+1) + I\big]$ onto the $-1$-eigenspaces, which give the complementary subspaces $\{ \ker P_j^\lambda \}_{j\in [n]}$.
This does not lead to any new subspace ensembles since the complementary subspaces can be obtained by replacing $\lambda$ with its \textbf{transpose} $\lambda'$ (shown in Figure~\ref{fig: transpose}) and then applying a global unitary, as we now explain.
By Lemma~3.6.10 of~\cite{CeccheriniSST:10}, there exists a unitary $U \in \mathbb{R}^{\operatorname{Tab}(\lambda') \times \operatorname{Tab}(\lambda)}$ such that 
\[
U \pi_\lambda(\sigma) U^{\top} = \operatorname{sgn}(\sigma) \pi_{\lambda'}(\sigma)
\qquad
\forall \sigma \in S_{n+1}.
\]
For this choice of unitary,
\begin{equation}
\label{eq: transpose projections}
U P_j^\lambda U^{\top} = \tfrac{1}{2}\big[ - \pi_{\lambda'}(j,n+1) + I\big] = I - P_j^{\lambda'}
\qquad
\forall j \in [n],
\end{equation}
and it follows that $U(\ker P_j^\lambda) = \operatorname{im} P_j^{\lambda'}$ for each $j \in [n]$.
\end{remark}

\begin{example}
\label{ex: a=1}
Suppose $\lambda = (n+1)^1$ is depicted by a rectangle with a single row.
As we now show, $\mathcal{W}_\lambda$ consists of $n$ subspaces with rank $r_\lambda = 1$ in an ambient space of dimension $d_\lambda = 1$.
Indeed, $d_\lambda = 1$ since there is only one standard tableau with shape $\lambda$, namely,
\begin{equation}
\label{eq: a=1 tableau}
T=\,
\ytableausetup{boxsize=28pt}
\ytableausetup{centertableaux}
\begin{ytableau}
1 & 2 & \cdots & n\!+\!1
\end{ytableau}
\,.
\ytableausetup{boxsize=normal}
\ytableausetup{nocentertableaux}
\end{equation}
Furthermore, $\pi_\lambda$ is the trivial representation since for any $j \in [n]$, 
\[
D_T(j+1,j)=c_T(j+1)-c_T(j)=j-(j-1)=1;
\]
substituting this value in~\eqref{eq: Youngs orthogonal form} shows that $\pi_\lambda(j,j+1)e_T = e_T$ for every $j$, so that $\pi_\lambda$ coincides with the trivial representation on a generating set of $S_{n+1}$.
Thus, for each $j \in [n]$, we have
\[
P_j^\lambda 
= \tfrac{1}{2} \big[\pi_\lambda(j, \, n+1) + I\big]
= I.
\]
\end{example}

\begin{example}
\label{ex: b=1}
Now suppose $\lambda = 1^{n+1}$ is depicted by a rectangle with a single column.
Then $\lambda$ is the transpose of the partition from the previous example, and Remark~\ref{rem: transpose} implies $\mathcal{W}_\lambda$ is made of $n$ subspaces with trivial rank $r_\lambda = 0$ in a space of dimension $d_\lambda = 1$.
One can also see this directly: $d_\lambda = 1$ since there is only one standard tableau $T$ with shape $\lambda$, namely, the transpose of the tableau from  \eqref{eq: a=1 tableau}.
For each $j\in [n]$,
\[
D_T(j+1,j)=c_T(j+1)-c_T(j)
= (-j)-(-j+1)
= -1,
\]
so that $\pi_\lambda(j,j+1)e_T = -e_T$ in~\eqref{eq: Youngs orthogonal form}.
Thus, $\pi_\lambda$ agrees with the sign character on a generating set.
It follows that
\[
P_j^\lambda 
= \tfrac{1}{2} \big[ \pi_\lambda(j, \, n+1) + I \big]
= \tfrac{1}{2} \big[ \operatorname{sgn}(j, \, n+1)+1 \big]I
= 0
\qquad
\forall j \in [n].
\]
\end{example}

\begin{example}
\label{ex: 2^2}
Finally, consider the example $\lambda = 2^2$.
Then $n=3$, and the ambient space for $\mathcal{W}_\lambda$ has dimension $d_\lambda = 2$ since there are exactly two standard tableaux with shape $\lambda$:
\[
\ytableausetup{centertableaux}
T_1=\,
\begin{ytableau}
1 & 3 \\
2 & 4
\end{ytableau}\,, \qquad
T_2=\,
\begin{ytableau}
1 & 2 \\
3 & 4
\end{ytableau}
\,.
\ytableausetup{nocentertableaux}
\]
Next, to find the projections
\[
P_j^\lambda
= \tfrac{1}{2} \big[ \pi_\lambda(j, \, 4) + I \big],
\qquad
j \in [3],
\]
first apply~\eqref{eq: Youngs orthogonal form} to obtain
\[
\pi_\lambda(1,2)
= \left[ \begin{smallmatrix*}[r] \vphantom{\sqrt{3}}-1 & 0 \\ \vphantom{\sqrt{3}}0 & 1 \end{smallmatrix*} \right],
\qquad
\pi_\lambda(2,3)
= \tfrac{1}{2} \left[ \begin{smallmatrix*}[r] 1 & \sqrt{3} \\ \sqrt{3} & -1 \end{smallmatrix*} \right],
\qquad
\pi_\lambda(3,4)
= \left[ \begin{smallmatrix*}[r] \vphantom{\sqrt{3}}-1 & 0 \\ \vphantom{\sqrt{3}}0 & 1 \end{smallmatrix*} \right].
\]
To find the images of the other transpositions $(j,\, 4)$, compute
\[
\pi_\lambda(2,4)
= \pi_\lambda(2,3)
\cdot
\pi_\lambda(3,4)
\cdot
\pi_\lambda(2,3)
= \tfrac{1}{2} \left[ \begin{smallmatrix*}[r] 1 & -\sqrt{3} \\ -\sqrt{3} & -1 \end{smallmatrix*} \right]
\]
and
\[
\pi_\lambda(1,4)
= \pi_\lambda(1,2)
\cdot
\pi_\lambda(2,4)
\cdot
\pi_\lambda(1,2)
= \tfrac{1}{2} \left[ \begin{smallmatrix*}[r] 1 & \sqrt{3} \\ \sqrt{3} & -1 \end{smallmatrix*} \right].
\]
Then
\[
P_1^\lambda
= \tfrac{1}{4} \left[ \begin{smallmatrix*}[r] 3 & \sqrt{3} \\ \sqrt{3} & 1 \end{smallmatrix*} \right],
\qquad
P_2^\lambda
= \tfrac{1}{4} \left[ \begin{smallmatrix*}[r] 3 & -\sqrt{3} \\ -\sqrt{3} & 1 \end{smallmatrix*} \right],
\qquad
P_3^\lambda
= \left[ \begin{smallmatrix*}[r] \vphantom{\sqrt{3}}0 & 0 \\ \vphantom{\sqrt{3}}0 & 1 \end{smallmatrix*} \right]
\]
are projections of rank $r_\lambda = 1$.
Specifically, $\mathcal{W}_\lambda$ is the sequence of lines spanned by columns of the ``Mercedes--Benz frame''
\[
\Phi =
\tfrac{1}{2} 
\left[ \begin{array}{rrr}
-\sqrt{3} & \sqrt{3} & 0 \\
-1 & -1 & 2
\end{array} \right].
\]
\end{example}

As in the last example, $\mathcal{W}_\lambda$ has a lot of symmetry for any choice of $\lambda$.

\begin{lemma}
For every $\lambda \vdash (n+1)$, $\mathcal{W}_\lambda$ is totally symmetric: 
given any $\sigma \in S_n$, there exists a unitary $U \in \mathbb{R}^{\operatorname{Tab}(\lambda) \times \operatorname{Tab}(\lambda)}$ such that 
\begin{equation}
    \label{eq: total symmetry}
    U P_j^\lambda U^\top = P_{\sigma(j)}^\lambda
    \qquad
    \forall j \in [n].
\end{equation}
\end{lemma}

\begin{proof}
Choose any $\sigma \in S_n$, and consider it to be an element of $S_{n+1}$ by defining $\sigma(n+1)=n+1$. 
Then it is easy to check that $U := \pi_\lambda(\sigma)$ satisfies~\eqref{eq: total symmetry}.
\end{proof}

As an easy consequence, the subspaces in $\mathcal{W}_\lambda$ all have the same dimension, which we call $r_\lambda$.
We now compute this dimension.

\begin{theorem}
\label{thm: r and d}
Let $\lambda$ be a partition of $n+1 \geq 2$, and consider $\mathcal{W}_\lambda = \{ \operatorname{im} P_j^\lambda \}_{j\in [n]}$.
\begin{itemize}
    \item[(a)]
    For each $j \in [n]$, $P_j^\lambda$ has rank $r_\lambda$ equal to the number of standard tableaux $T$ with shape $\lambda$ satisfying $T_{1,2} = 2$.
    \item[(b)]
    If $\lambda = b^a$ is depicted by a rectangle with $a$ rows and $b$ columns, then the number of standard tableaux with shape $\lambda$ is exactly
    \[
    d_\lambda 
    = (ab)! \cdot \prod_{k=0}^{a-1} \frac{k!}{(b+k)!}
    = (ab)! \cdot \prod_{k=0}^{b-1} \frac{k!}{(a+k)!}.
    \]
    \item[(c)]
    If $\lambda = b^a$, then
    \[
    r_\lambda 
    = \frac{(a+1)(b-1)}{2(ab-1)} \cdot d_\lambda.  
    \]
\end{itemize}
\end{theorem}

Theorem~\ref{thm: r and d}(b) is known, but we include a proof for completeness. 
Our argument uses the following.

\begin{proposition}
[Frobenius--Young; Proposition~4.2.10 in~\cite{CeccheriniSST:10}]
\label{prop: Frobenius Young}
When $\lambda_a > 0$, the number of standard tableaux with shape $\lambda = (\lambda_1,\ldots,\lambda_a) \vdash (n+1)$ is exactly
\[
d_\lambda
= \frac{ (n+1)! }{ \prod_{i=1}^a (\lambda_i + a - i)! }
\cdot \prod_{j=1}^a \prod_{i=1}^{j-1} (\lambda_i - \lambda_j - i + j),
\]
where we interpret any empty products as~1.
\end{proposition}

\begin{figure}
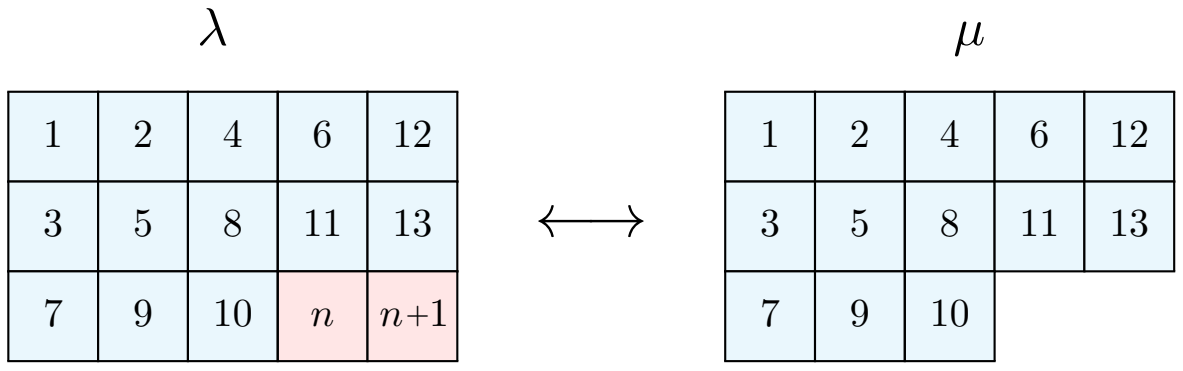

\centering

\begin{tabular}{ccc}
$\lambda$ 
&
& 
$\mu$ 
\\[5pt]
\scalebox{0.75}{ 
\ytableausetup{boxframe=0.0533em} 
\ytableausetup{boxsize=22pt}
\ytableausetup{centertableaux}
\begin{ytableau}
*(cyan!7) 1 & *(cyan!7) 2 & *(cyan!7) 4 & *(cyan!7) 6 & *(cyan!7) 12 \\
*(cyan!7) 3 & *(cyan!7) 5 & *(cyan!7) 8 & *(cyan!7) 11 & *(cyan!7) 13 \\
*(cyan!7) 7 & *(cyan!7) 9 & *(cyan!7) 10 & *(red!10) n & *(red!10) \hspace{1pt} n \hspace{-1.75pt} \mathbin{\vcenter{\hbox{$\scriptstyle +$}}} \hspace{-2.375pt} 1 
\end{ytableau}   
}
& 
\scalebox{.8}{\Large $\longleftrightarrow$}
& 
\scalebox{0.75}{ 
\begin{ytableau}
*(cyan!7) 1 & *(cyan!7) 2 & *(cyan!7) 4 & *(cyan!7) 6 & *(cyan!7) 12 \\
*(cyan!7) 3 & *(cyan!7) 5 & *(cyan!7) 8 & *(cyan!7) 11 & *(cyan!7) 13 \\
*(cyan!7) 7 & *(cyan!7) 9 & *(cyan!7) 10 
\end{ytableau}    
\ytableausetup{boxframe=normal}
\ytableausetup{boxsize=normal}
\ytableausetup{nocentertableaux} 
}
\end{tabular}

\caption{
The set of standard tableaux with shape $\lambda = b^a$ having an $n$ in the $(a,b-1)$ box, as on the left, is in bijection with the set of standard tableaux with shape $\mu = (b^{a-1},b-2)$, as on the right. 
}
\label{fig: r_lambda = d_mu}
\end{figure}

\begin{proof}[Proof of Theorem~\ref{thm: r and d}]
For (a), select any $j \in [n]$, find $\sigma \in S_{n+1}$ with $\sigma(j)=1$ and $\sigma(n+1) = 2$, and consider the projection
\[
Q := \pi_\lambda(\sigma) P_j^\lambda \pi_\lambda(\sigma)^\top
= \pi_\lambda(\sigma) \cdot \tfrac{1}{2} \big[ \pi_\lambda(j,n+1) + I \big] \cdot \pi_\lambda(\sigma^{-1})
= \tfrac{1}{2} \big[ \pi_\lambda\big(\sigma(j,n+1)\sigma^{-1}\big) + I \big]
= \tfrac{1}{2} \big[ \pi_\lambda(1,2) + I \big],
\]
which has rank equal to that of $P_j^\lambda$.
To prove (a), it suffices to compute the rank of $Q$ by showing $\pi_\lambda(1,2)$ is a diagonal matrix with diagonal entries given by
\begin{equation}
\label{eq: pi 1 2}
\pi_\lambda(1,2) e_T = \begin{cases}
e_T & \text{if }T_{1,2} = 2, \\
-e_T & \text{else}
\end{cases}
\qquad
\forall T \in \operatorname{Tab}(\lambda).
\end{equation}
Indeed, in any standard tableau $T \in \operatorname{Tab}(\lambda)$, the number~1 must appear in box $(1,1)$ and the number~$2$ must appear in box $(1,2)$ or $(2,1)$.
When $T_{1,2} = 2$, the axial distance from $2$ to $1$ in~\eqref{eq: Youngs orthogonal form} is
\[
D_T(2,1) 
= c_T(2)-c_T(1)
= 1 - 0
= 1,
\]
so that $\pi_\lambda(1,2) e_T = e_T$.
When $T_{2,1} = 2$, the axial distance is instead
\[
D_T(2,1) 
= c_T(2)-c_T(1)
= -1 - 0
= -1,
\]
so that $\pi_\lambda(1,2) e_T = -e_T$.
This completes the proof of~(a).

For (b), assume $\lambda = b^a$.
Applying Proposition~\ref{prop: Frobenius Young} with $\lambda_1 = \cdots = \lambda_a=b$, we find
\begin{equation}
\label{eq: d lambda preindex}
d_\lambda
= \frac{(ab)!}{\prod_{i=1}^a (b+a-i)!}
\cdot \prod_{j=1}^a \prod_{i=1}^{j-1} (j-i)
= \frac{(ab)!}{\prod_{i=1}^a (b+a-i)!}
\cdot \prod_{j=1}^a (j-1)!.
\end{equation}
Reindexing the bottom product with $k=a-i$ and the product on the right with $l=j-1$, we obtain
\[
d_\lambda
= (ab)! \cdot \frac{ \prod_{l=0}^{a-1} l! }{ \prod_{k=0}^{a-1} (b+k)! }
= (ab)! \cdot \prod_{k=0}^{a-1} \frac{ k! }{ (b+k)! }.
\]
For the other formula, recall from Remark~\ref{rem: transpose} that $\lambda$ and its transpose $\lambda' = a^b$ yield representations with isomorphic spaces; consequently, $d_\lambda = d_{\lambda'}$.
Applying the above display for $\lambda'$, it follows that
\[
d_\lambda 
= d_{\lambda'}
= (ab)! \cdot \prod_{k=0}^{b-1} \frac{ k! }{ (a+k)! }.
\]

For (c), continue to assume $\lambda = b^a$.
If $a=1$ or $b=1$, then~(c) holds by Example~\ref{ex: a=1} or Example~\ref{ex: b=1}, respectively; hence we may assume $a,b \geq 2$.
It will be convenient to think of $r_\lambda$ as being
\[
r_\lambda 
= \operatorname{rank} P_n^\lambda 
= \operatorname{rank} \tfrac{1}{2} \big[ \pi_\lambda(n,n+1) + I \big].
\]
To compute this, first observe that any standard tableau with rectangular shape $\lambda = b^a$ must have $n+1$ in box $(a,b)$ and $n$ in box $(a,b-1)$ or $(a-1,b)$.
Then an argument similar to our proof of~(a) shows $\pi_\lambda(n,n+1)$ is diagonal with
\[
\pi_\lambda(n,n+1) e_T = \begin{cases}
e_T & \text{if }T_{a,b-1} = n, \\
-e_T & \text{else}
\end{cases}
\qquad
\forall T \in \operatorname{Tab}(\lambda).
\]
It follows that $r_\lambda$ is the number of standard tableaux $T \in \operatorname{Tab}(\lambda)$ with $T_{a,b-1} = n$.
Such tableaux are completely determined by their entries in the subdiagram with shape $\mu := (b^{a-1},b-2)$, and restriction to this subdiagram gives a bijection with $\operatorname{Tab}(\mu)$.
(See Figure~\ref{fig: r_lambda = d_mu}.)
Thus, $r_\lambda = d_\mu$.

To compute $d_\mu$, we argue in cases.
If $b=2$, then $\mu = b^{a-1}$ is rectangular, and~(b) gives
\[
r_\lambda
= d_\mu
= (2a-2)! \cdot \prod_{k=0}^{1} \frac{k!}{(a-1+k)!}
= \frac{(2a-2)!}{(a-1)! \, a!}
\]
and
\[
d_\lambda
= (2a)! \cdot \prod_{k=0}^1 \frac{k!}{(a+k)!}
= \frac{(2a)!}{a! \, (a+1)!},
\]
so that
\[
\frac{r_\lambda}{d_\lambda}
= \frac{(2a-2)!}{(a-1)! \, a!} \cdot \frac{a! \, (a+1)!}{(2a)!}
= \frac{a+1}{2(2a-1)}.
\]
Now assume $b \geq 3$.
Applying Proposition~\ref{prop: Frobenius Young}, we find
\begin{align*}
r_\lambda 
= d_\mu
&= \frac{ (ab-2)! }{ \prod_{i=1}^a (\mu_i + a - i)!}
\cdot \prod_{j=1}^a \prod_{i=1}^{j-1} (\mu_i - \mu_j -i + j) \\[3 pt]
&= \frac{ (ab-2)! }{  \left[ \prod_{i=1}^{a-1} (b + a - i)! \right] \cdot (b-2)!}
\cdot \left[ \prod_{j=1}^{a-1} \prod_{i=1}^{j-1} (j-i) \right]
\cdot \prod_{i=1}^{a-1} (2-i+a) \\[3 pt]
&= \frac{ (ab-2)! }{ \prod_{i=1}^{a-1} (b+a-i)! } \cdot \left[ \prod_{j=1}^{a-1} (j-1)! \right] \cdot \frac{ (a+1)! }{2 \cdot (b-2)!}.
\end{align*}
Combining with~\eqref{eq: d lambda preindex}, we conclude that
\begin{align*}
\frac{r_\lambda}{d_\lambda}
&= \frac{ (ab-2)! \cdot (a+1)! \cdot \prod_{j=1}^{a-1} (j-1)! }{ 2 \cdot (b-2)! \cdot \prod_{i=1}^{a-1} (b+a-i)! }
\cdot \frac{ \prod_{i=1}^a (b+a-i)! }{ (ab)! \cdot \prod_{j=1}^a (j-1)! } \\[3 pt]
&= \frac{ (ab-2)! \cdot (a+1)! \cdot b! }{ 2 \cdot (b-2)! \cdot (ab)! \cdot (a-1)! } \\[3 pt]
&= \frac{ (a+1)(b-1) }{2(ab-1)}.
\end{align*}
This completes the proof.
\end{proof}

\begin{remark}
\label{rem: r lambda 0}
By Theorem~\ref{thm: r and d}(a), $r_\lambda = 0$ if and only if the Young diagram of $\lambda$ has exactly one column, that is, $\lambda = 1^a$ for some $a$.
To avoid trivialities, we will often avoid this case by adding a hypothesis that says the Young diagram of $\lambda$ has at least two columns.
\end{remark}

\subsection{Tight fusion frames}

We end this section by determining when $\mathcal{W}_\lambda$ is a tight fusion frame, meaning its \textbf{fusion frame operator} $\sum_{j=1}^n P_j^\lambda$ is a nonzero multiple of the identity.

\begin{theorem}
\label{thm: tight iff rectangle}
Let $\lambda$ be a partition of $n+1$.
Then $\mathcal{W}_\lambda$ is a tight fusion frame if and only if $\lambda$ is depicted by a rectangle with at least two columns, that is, $\lambda = b^a$ for some $a \geq 1$ and $b \geq 2$.
\end{theorem}

A proof appears further below.
It marks our first use of Young--Jucys--Murphy theory, which forms the backbone of our approach to computing restricted isometry constants.
Here is a little background.
For each $k \in [n+1]$, the corresponding \textit{Young--Jucys--Murphy element} in the group algebra $\mathbb{R}[S_{n+1}]$ is given by $ \sum_{j=1}^{k-1} (j,k)$.
The Young--Jucys--Murphy elements generate a commutative $*$-algebra.
This algebra is pivotal in some approaches to the representation theory of the symmetric group~\cite{CeccheriniSST:10}.
Thankfully for us, this algebra is very well understood.
For example, the proposition below amounts to describing its Gelfand transform~\cite{Folland:95}.
Roughly speaking, this is a kind of Fourier transform calculation for the Young--Jucys--Murphy algebra.

\begin{proposition}[Young--Jucys--Murphy spectra; p119 of~\cite{CeccheriniSST:10}]
\label{prop: YJM eigs}
For each partition $\lambda \vdash (n+1)$ and each integer $k \in [n+1]$, the matrix
\begin{equation}
\label{eq: YJM}
X_k^\lambda:=\sum_{j=1}^{k-1} \pi_\lambda(j,k) \in \mathbb{R}^{\operatorname{Tab}(\lambda) \times \operatorname{Tab}(\lambda)}
\end{equation}
is diagonal, where
\[
X_k^\lambda e_T = c_T(k) e_T
\qquad
\forall T \in \operatorname{Tab}(\lambda).
\]
\end{proposition}

\begin{proof}[Proof of Theorem~\ref{thm: tight iff rectangle}]
To begin, we expand the fusion frame operator for $\mathcal{W}_\lambda$ using Definition~\ref{defn: involution construction}:
\[
\sum_{j=1}^n P_j^\lambda 
= \sum_{j=1}^n \tfrac{1}{2} \big[ \pi_\lambda(j,n+1) + I\big] 
= \tfrac{1}{2} \left[ \sum_{j=1}^n \pi_\lambda(j,n+1) \right] + \tfrac{n}{2} I
= \tfrac{1}{2} X_{n+1}^\lambda + \tfrac{n}{2} I,
\]
where $X_{n+1}^\lambda$ is given by~\eqref{eq: YJM}.
Thus, the fusion frame operator is a nonzero multiple of the identity if and only if each $P_j^\lambda \neq 0$ and $X_{n+1}^\lambda$ is a multiple of~$I$.
By Remark~\ref{rem: r lambda 0} and Proposition~\ref{prop: YJM eigs}, this occurs if and only if $\lambda$ has more than one column and $\{c_T(n+1) : T \in \operatorname{Tab}(\lambda)\}$ has exactly one element, i.e., $n+1$ appears on exactly one superdiagonal among all standard tableaux with shape~$\lambda$.

Next, we connect the latter condition with the shape of $\lambda$.
We say a box in the Young diagram of $\lambda$ is \textbf{removable} if there are no boxes below or to the right of it; see Figure~\ref{fig: transpose}.
Equivalently, a box is removable if and only if it can be removed to produce the Young diagram of some partition $\mu \vdash n$.
We claim that the Young diagram of $\lambda$ has exactly one removable box if and only if $n+1$ appears on exactly one superdiagonal among all standard tableaux with shape $\lambda$.
This will complete the proof because the Young diagram has exactly one removable box if and only if $\lambda$ is rectangular.

Before proving the claim, first observe that a box is removable if and only if there exists a standard tableau with $n+1$ in that box.
Indeed, the reverse direction is clear; in the forward direction, remove the box to form the Young diagram of $\mu \vdash n$, then complete any standard tableau with shape $\mu$ to a standard tableau with shape $\lambda$ by putting $n+1$ in the removed box.

Now we prove the claim.
If there is just one removable box in the Young diagram, then there is just one place to put $n+1$, and so $n+1$ appears on just one superdiagonal.
Conversely, suppose $n+1$ appears on just one superdiagonal among all standard tableaux with shape $\lambda$.
Then all removable boxes appear on that superdiagonal.
It is easy to show there is at most one removable box on any given superdiagonal.
Hence, there is just one removable box in the Young diagram for $\lambda$.
\end{proof}

\section{Exactly computing restricted isometry constants}
\label{sec: explicit RIP}

Now we turn to our main result: an exact computation of restricted isometry constants.
Throughout this section, we focus on the special case where $n \geq 2$, $\lambda = b^a$, and $b \geq 2$, so that $\mathcal{W}_\lambda$ is a tight fusion frame and $r:=r_\lambda > 0$.
We will compute the restricted isometry constants of its \textit{Naimark complement}, whose definition we now recall.
First consider a fusion synthesis matrix 
$\Phi = \left[ \begin{array}{ccc} \Phi_1 & \cdots & \Phi_n \end{array} \right]$
for $\mathcal{W}_\lambda$, where each $\Phi_j \in \mathbb{R}^{\operatorname{Tab}(\lambda) \times r}$ is an isometry onto the image of $P_j^\lambda$.
Since $\mathcal{W}_\lambda$ is a tight fusion frame,
\begin{equation}
\label{eq: Phi tight}
\Phi \Phi^\top = \sum_{j=1}^n \Phi_j \Phi_j^\top = \sum_{j=1}^n P_j^\lambda = \alpha I
\end{equation}
for some $\alpha \neq 0$.
Specifically, abbreviating $d:=d_\lambda$, we have $\alpha = \tfrac{nr}{d}$, as seen by taking the trace of both sides of the equation $\sum_{j=1}^n P_j^\lambda = \alpha I$.
By~\eqref{eq: Phi tight}, the $d \times nr$ matrix $\alpha^{-1/2} \Phi$ has orthonormal rows.
In particular, $d \leq nr$; in fact, $d < nr$ since one can use Theorem~\ref{thm: r and d}(c) and the assumption $n \geq 2$ to show that $d \neq nr$.
Since every orthonormal sequence extends to an orthonormal basis, we can add more rows to $\alpha^{-1/2} \Phi$ to form a unitary matrix $U=\left[ \begin{smallmatrix*} \alpha^{-1/2} \Phi \\ \beta^{-1/2} \Psi \end{smallmatrix*} \right]$, where $\beta > 0$ is a constant we will determine shortly, and where 
$\Psi = \left[ \begin{array}{ccc} \Psi_1 & \cdots & \Psi_n \end{array} \right]$
for some $\Psi_j \in \mathbb{R}^{(nr-d) \times r}$.
To determine an appropriate constant $\beta$, use the fact that $U$ has orthonormal columns to compute, for each $j \in [n]$,
\[I_r 
= \left[ \begin{smallmatrix*} 
\alpha^{-1/2} \Phi_j \\ \beta^{-1/2} \Psi_j 
\end{smallmatrix*} \right]^\top 
\left[ \begin{smallmatrix*} 
\alpha^{-1/2} \Phi_j \\ \beta^{-1/2} \Psi_j 
\end{smallmatrix*} \right] 
= \alpha^{-1} I_r + \beta^{-1} \Psi_j^\top \Psi_j.
\]
Thus, each $\Psi_j^\top \Psi_j = \beta\cdot \tfrac{nr-d}{nr} I_r$, and choosing $\beta := \tfrac{nr}{nr-d}$ ensures that each $\Psi_j$ is an isometry.
Furthermore, $\Psi$ is the fusion synthesis matrix of a tight fusion frame since $U$ has orthonormal rows, so that $I = \beta^{-1} \Psi \Psi^\top = \beta^{-1} \sum_{j=1}^n \Psi_j \Psi_j^\top$.
We write $\mathcal{W}_\lambda^c := \{ \operatorname{im} \Psi_j \}_{j=1}^n$ for this fusion frame, which is defined to be a \textbf{Naimark complement} of $\mathcal{W}_\lambda$.
While $\mathcal{W}_\lambda^c$ is not uniquely determined by the description above, it is determined up to unitary equivalence; indeed, its fusion Gram matrix $G^c:=\Psi^\top \Psi$ is completely determined by the fusion Gram matrix $G:=\Phi^\top \Phi$ of $\mathcal{W}_\lambda$ since $U$ has orthonormal columns, so that $I = U^\top U = \alpha^{-1} \Phi^\top \Phi + \beta^{-1} \Psi^\top\Psi$ and
\[
G^c = \tfrac{nr}{nr-d} I - \tfrac{d}{nr-d} G.
\]
For any choice of nonempty subset $K \subseteq [n]$, the corresponding partial Gram matrices $G_K^c$ and $G_K$ of $\mathcal{W}_\lambda^c$ and $\mathcal{W}_\lambda$ are similarly related; by taking principal submatrices in the equation above,
\begin{equation}
\label{eq: Naimark partial Gram}
G_K^c = \tfrac{nr}{nr-d} I - \tfrac{d}{nr-d} G_K.
\end{equation}

The following is our main result, which gives the exact restricted isometry constants of $\mathcal{W}_\lambda^c$.

\begin{theorem}
\label{thm: Naimark deltas}
Assume $n \geq 2$, and consider a partition $\lambda = b^a \neq 2^2$ of $n+1$ depicted by a rectangle with $a \geq 1$ rows and $b\geq 2$ columns, so that $n=ab-1$.
Next, abbreviate
\begin{equation}
\label{eq: tau}
\tau := \tfrac{2}{(a+1)(b-1)-2}
= \tfrac{d_\lambda}{nr_\lambda-d_\lambda}.
\end{equation}
Then for any $k \in [n]$, the $k$th restricted isometry constant of $\mathcal{W}_\lambda^c$ is exactly
\begin{equation}
\label{eq: Naimark deltas}
\delta_k(\mathcal{W}_\lambda^c)
= \begin{cases}
\tau(k-1) & \text{if }k < b-1, \\[3 pt]
\tfrac{\tau}{2}(k-1) + \tfrac{\tau}{2}(b-2)   & \text{if } b-1 \leq k \leq a(b-1), \\[3 pt]
1 & \text{if } k > a(b-1).
\end{cases}
\end{equation}
In particular,
\[
\delta_k(\mathcal{W}_\lambda^c) - \delta_{k-1}(\mathcal{W}_\lambda^c)
=
\begin{cases}
\tau & \text{if }2 \leq k \leq b-1, \\[3 pt]
\tfrac{\tau}{2} & \text{if } b-1 < k \leq a(b-1), \\[3 pt]
0 & \text{if } k > a(b-1)
\end{cases}
\]
for $2 \leq k \leq n$.
\end{theorem}

\begin{example}
\label{ex: 2^2 W^c}
The case $\lambda = 2^2$ is exceptional in Theorem~\ref{thm: Naimark deltas} because $\delta_3(\mathcal{W}_\lambda^c) = 2$, contrary to~\eqref{eq: Naimark deltas}.
Indeed, as a consequence of Example~\ref{ex: 2^2}, the Naimark complement $\mathcal{W}_\lambda^c$ has fusion synthesis matrix $\Phi^c$ and fusion Gram matrix $G^c$ given by
\[
\Phi^c = \left[ \begin{smallmatrix*}[r] 1 & 1 & 1 \end{smallmatrix*} \right]
\qquad
\text{and}
\qquad
G^c = \left[ \begin{smallmatrix*}[r] 
1 & 1 & 1 \\
1 & 1 & 1 \\
1 & 1 & 1
\end{smallmatrix*} \right],
\]
respectively.
Then $\delta_3(\mathcal{W}_\lambda^c) = 2$ by Proposition~\ref{prop: deltak}.
\end{example}

\begin{corollary}
\label{cor: block sparsity limits}
Assume $n \geq 2$, and consider a partition $\lambda = b^a \neq 2^2$ of $n+1$ depicted by a rectangle with $a \geq 1$ rows and $b\geq 2$ columns, so that $n=ab-1$.
Then for any $\delta > 0$, the corresponding block sparsity limit~\eqref{eq: sparsity limit} of $\mathcal{W}_\lambda^c$ is exactly
\begin{equation}
\label{eq: k deltas}
k_\delta(\mathcal{W}_\lambda^c) 
= \begin{cases}
\bigl\lceil \tfrac{\delta}{2}(ab-a+b-3) \bigr\rceil & \text{if }0 < \delta < \tfrac{2b-4}{ab-a+b-3}, \\[4 pt]
\bigl\lceil \delta (ab-a+b-3)-b+2 \bigr\rceil & \text{if }\tfrac{2b-4}{ab-a+b-3} \leq \delta \leq 1, \\[4 pt]
n & \text{if }\delta > 1.
\end{cases}
\end{equation}
\end{corollary}

\begin{proof}[Proof of Corollary~\ref{cor: block sparsity limits}, assuming Theorem~\ref{thm: Naimark deltas}]

Abbreviate $\tau:= \tfrac{2}{ab-a+b-3}$, as in Theorem~\ref{thm: Naimark deltas}.
In the following, we repeatedly use the fact that the cutoff between the first and second cases in~\eqref{eq: k deltas} is exactly
\[
\delta_{b-1}(\mathcal{W}_\lambda^c) = \tau(b-2)
= \tfrac{2b-4}{ab-a+b-3}.
\]

To begin, suppose we are in the first case in~\eqref{eq: k deltas}, that is, $0 < \delta < \delta_{b-1}(\mathcal{W}_\lambda^c)$.
To compute
\[
k_\delta(\mathcal{W}_\lambda^c) = \max \{ k \in [n]: \delta_k(\mathcal{W}_\lambda^c) < \delta \}, 
\]
first observe from~\eqref{eq: Naimark deltas} that $\delta_k(\mathcal{W}_\lambda^c)$ strictly increases as $k$ advances from 1 to $ab-a$.
Since $\delta < \delta_{b-1} \leq \delta_{ab-a}$, it follows that $k_\delta(\mathcal{W}_\lambda^c) < b-1$.
In particular, we may restrict our attention to the first case in~\eqref{eq: Naimark deltas}, so that $k_\delta(\mathcal{W}_\lambda^c)$ is the largest integer $k < b-1$ with $\tau(k-1) < \delta$, i.e., $k<\tfrac{\delta}{\tau}+1$.
A little thought shows $k_\delta = \lceil \tfrac{\delta}{\tau} \rceil \leq b-2$, which matches~\eqref{eq: k deltas}.

Next, in the exceptional case where $\delta = \delta_{b-1}$, we clearly have $k_\delta(\mathcal{W}_\lambda^c) = b-2$, which matches~\eqref{eq: k deltas}.

Now suppose $\delta_{b-1} < \delta \leq 1$.
To find the appropriate case in~\eqref{eq: Naimark deltas}, first observe that we clearly have $k_\delta(\mathcal{W}_\lambda^c) \geq b-1$, while $k_\delta(\mathcal{W}_\lambda^c) < ab-a$ since $\delta_{ab-a}(\mathcal{W}_\lambda^c) = 1$.
Hence, we may restrict our attention to the second case in~\eqref{eq: Naimark deltas}, so that $k_\delta(\mathcal{W}_\lambda^c)$ is the largest integer $k \in (b-2,ab-a)$ with $\tfrac{\tau}{2}(k-1) + \tfrac{\tau}{2}(b-2) < \delta$.
A little thought shows $k_\delta = \bigl\lceil \tfrac{2\delta}{\tau} - b + 2 \bigr\rceil \in (b-2,ab-a)$, which matches~\eqref{eq: k deltas}.

Finally, if $\delta > 1$ then $\delta_k(\mathcal{W}_\lambda^c) < \delta$ for all $k \leq n$ and so $k_\delta(\mathcal{W}_\lambda^c) = n$.
\end{proof}

In the remainder of this section, we prove Theorem~\ref{thm: Naimark deltas} using the plan from the introduction.
Here is a little reminder.
Fix isometries $\Phi_1,\ldots,\Phi_n \in \mathbb{R}^{\operatorname{Tab}(\lambda)\times r_\lambda}$ for $\mathcal{W}_\lambda$.
For any nonempty subset $K \subseteq [n]$, consider the partial fusion synthesis matrix $\Phi_K \in (\mathbb{R}^{\operatorname{Tab}(\lambda)\times r_\lambda})^{1 \times K}$ and the partial fusion frame operator $F_K:=\Phi_K \Phi_K^\top$, namely,
\begin{equation}
\label{eq: FK}
F_K
= \sum_{j\in K} P_j^\lambda
= \tfrac{|K|}{2} I + \tfrac{1}{2} \sum_{j \in K} \pi_\lambda(j,n+1)
\in \mathbb{R}^{\operatorname{Tab}(\lambda) \times \operatorname{Tab}(\lambda)}.
\end{equation}
Then $F_K$ has the same nonzero eigenvalues as the partial fusion Gram matrix $G_K = \Phi_K^\top \Phi_K$.
Since $G_K^c$ is a linear combination of $G_K$ and $I$, the spectrum of $F_K$ determines the spectrum of $G_K^c$.
Hence, the combined spectra of $F_K$ for all $K \subseteq [n]$ determine the restricted isometry constants of $\mathcal{W}_\lambda^c$.
We now find those spectra.

\begin{lemma}
\label{lem: FK eigs}
Let $\lambda$ be a partition of $n+1$.
Select $k \in [n]$ and $K \subseteq [n]$ with $|K| = k$, and let $F_K$ be given by~\eqref{eq: FK}.
Then
\[
\sigma(F_K) = \{ \tfrac{m+k}{2} : m \in \mathbb{Z} \text{ and } A_{k,m} \text{ is nonempty} \},
\]
where
\[
A_{k,m} := \{ T \in \operatorname{Tab}(\lambda) : c_T(k+1) = m \}
\]
is the set of all standard tableaux with shape $\lambda$ for which $k+1$ appears on the $m$th superdiagonal.
Furthermore, the multiplicity of any $\tfrac{m+k}{2} \in \sigma(F_K)$ is the cardinality of $A_{k,m}$, i.e., the number of such tableaux.
\end{lemma}

\begin{proof}
Choose $\nu \in S_{n+1}$ such that $\nu(K) = [k]$ and $\nu(n+1)=k+1$, and apply~\eqref{eq: FK} to observe that
\begin{align*}
\pi_\lambda(\nu) F_K  \pi_\lambda(\nu)^{\top}
= \pi_\lambda(\nu) \left( \tfrac{k}{2} I + \tfrac{1}{2} \sum_{j \in K} \pi_\lambda(j,n+1) \right) \pi_\lambda(\nu^{-1})
&= \tfrac{k}{2} I + \tfrac{1}{2} \sum_{j \in K} \pi_\lambda\big( \nu(j,n+1)\nu^{-1} \big) \\
&= \tfrac{k}{2} I + \tfrac{1}{2} \sum_{j \in [k]} \pi_\lambda(j,k+1) \\
&= \tfrac{k}{2}I+ \tfrac{1}{2}  X_{k+1}^\lambda,
\end{align*}
where $X_{k+1}^\lambda$ is as in~\eqref{eq: YJM}.
Hence, the spectrum of $F_K$ coincides with that of $\tfrac{1}{2} X_{k+1}^\lambda + \tfrac{k}{2} I$, including multiplicities. 
The lemma now follows from Proposition~\ref{prop: YJM eigs}.
\end{proof}

In practice, it can be hard to interpret Lemma~\ref{lem: FK eigs} to find the complete spectrum of $F_K$.
For our use case, it will be enough to find the top and bottom eigenvalues, as below.

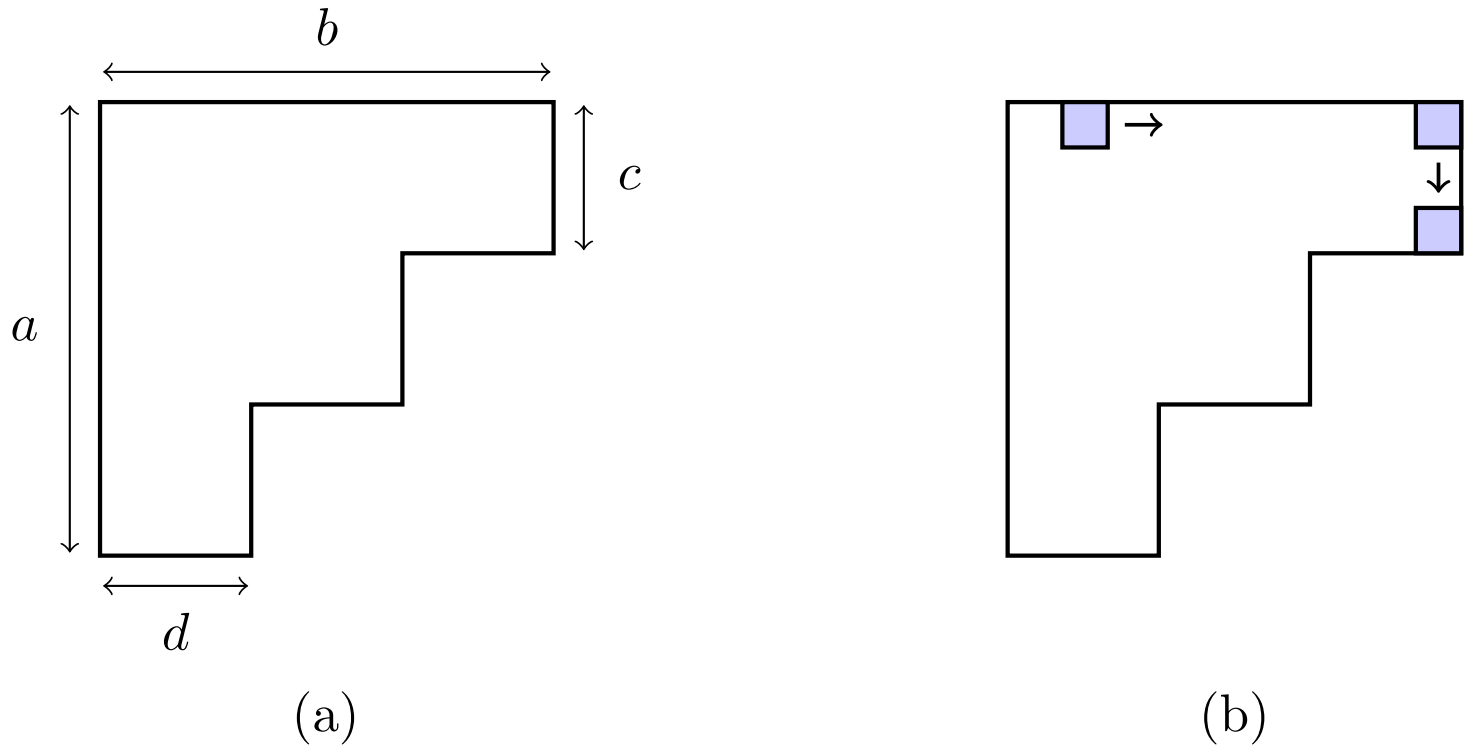
\begin{figure}
\centering
\begin{tabular}{cc}
\begin{tikzpicture}
    \draw[thick] (0,0) -- (1,0) -- (1,1) -- (2,1) -- (2,2) -- (3,2) -- (3,3) -- (0,3) -- cycle;
    
    \draw[<->] (-0.2,0+0.02) -- (-0.2,3-0.02);
    \draw[<->] (0+0.02,3+0.2) -- (3-0.02,3+0.2);
    
    \node[] at (-0.5,1.5) {$a$};
    \node[] at (1.5,3.5) {$b$};
    
    \draw[<->] (3+0.2,2+0.02) -- (3+0.2,3-0.02);
    \draw[<->] (0+0.02,0-0.2) -- (1-0.02,0-0.2);
    
    \node[] at (3.5,2.5) {$c$};
    \node[] at (0.5,-0.5) {$d$};
\end{tikzpicture} 
& \hspace{50pt}
\begin{tikzpicture}
    \draw[thick] (0,0) -- (1,0) -- (1,1) -- (2,1) -- (2,2) -- (3,2) -- (3,3) -- (0,3) -- cycle;

    \filldraw[thick,fill=blue!20] (0.662,3) rectangle (0.662-0.3,3-0.3);
    \filldraw[thick,fill=blue!20] (3,3) rectangle (3-0.3,3-0.3);
    \filldraw[thick,fill=blue!20] (3,2.3) rectangle (3-0.3,2.3-0.3);

    \draw[line width = .7pt,->] (0.775,3-0.15) -- (1.025,3-0.15);
    \draw[line width = .7pt,->] (3-0.15,2.6) -- (3-0.15,2.4);
    
    \node[] at (0.5,-0.5) {\phantom{$d$}};
\end{tikzpicture} \\
(a) & \hspace{50pt} (b)
\end{tabular}
\caption{
(a) The parameters $a,b,c,d$ in Theorem~\ref{thm: FK eigs}.
(b) The extremal placement of $k+1$ as $k$ grows from $1$ to $n$ in the proof of Theorem~\ref{thm: FK eigs}.}
\label{fig: FK eigs}
\end{figure}

\begin{theorem}
\label{thm: FK eigs}
Let $\lambda \vdash (n+1)$ be depicted by a Young diagram whose first column has length $a$, first row has length $b$, last column has length $c$, and last row has length $d$, as in Figure~\ref{fig: FK eigs}(a).
Then for any $k \in [n]$ and any $K \subseteq [n]$ with $|K| = k$, the partial fusion frame operator $F_K$ in~\eqref{eq: FK} has
\[
\lambda_{\min}(F_K)=
\makebox[200 pt][l]{
\ensuremath{
\begin{cases}
    0 & \text{if }k < a-1, \\[4 pt]
    \frac{k-a+1}{2} & \text{if } a-1 \leq k \leq n-d+1, \\[4 pt]
    \frac{2k-n-a+d}{2} & \text{if } k > n-d+1
\end{cases}
}
}
\]
and
\[
\lambda_{\max}(F_K)=
\makebox[200 pt][l]{
\ensuremath{
\begin{cases}
    k  & \text{if }k < b-1, \\[4 pt]
    \frac{k+b-1}{2}  & \text{if }  b-1 \leq k \leq n-c+1, \\[4 pt]
    \frac{n+b-c}{2} & \text{if }  k > n-c+1.
\end{cases}
}
}
\]
\end{theorem}

For the reader worried about the formula for $\lambda_{\min}(F_K)$ above: it holds that $a-1 \leq n-d+1$ since
\[
n+1-d \geq ad-d = (a-1)d \geq a-1.
\]
Likewise, $b-1 \leq n-c+1$ in the formula for $\lambda_{\max}(F_K)$ since
\[
n+1 - c \geq bc -c = (b-1)c \geq b-1.
\]

\begin{proof}[Proof of Theorem~\ref{thm: FK eigs}]
We begin with the formula for $\lambda_{\max}(F_K)$.
By Lemma~\ref{lem: FK eigs},
\[
\lambda_{\max}(F_K) 
= \tfrac{k}{2} + \tfrac{1}{2} \max \{ m \in \mathbb{Z} : \text{some $T \in \operatorname{Tab}(\lambda)$ has $k+1$ on the $m$th superdiagonal}\}.
\]
The max above asks to push $k+1$ as far up and to the right as possible in a standard tableau with shape $\lambda$.
In the following proof, we show that as $k$ grows from $1$ to $n$, the extremal position of $k+1$ marches along the top row until it reaches the top-right corner, where it sits for a while, and then it walks down the far right column, as in Figure~\ref{fig: FK eigs}(b).
These three stages yield the three cases in our formula for $\lambda_{\max}(F_K)$.

First, consider the case where $k < b-1$.
We show that
\[
\max \{ m \in \mathbb{Z} : \text{some $T \in \operatorname{Tab}(\lambda)$ has $k+1$ on the $m$th superdiagonal}\} = k.
\]
For the upper bound, suppose $m \in \mathbb{Z}$ and  some standard tableau $T$ with shape $\lambda$ has $T_{ij} = k+1$ with $m = j-i$.
Here, $j-1 \leq k$ since every box to the left of $(i,j)$ contains a different number less than $k+1$.
Thus,
\[
m = j - i
\leq (k+1) - 1
= k.
\]
For the lower bound, consider the ``row superstandard tableau''
with shape $\lambda$, which assigns $1,\ldots,{n+1}$ in order from left to right, starting with the first row, then moving on to the second row, and so on, as shown in Figure~\ref{fig: tableaux exs}(a).
It is standard, and $k+1$ lands in the first row since $k+1 < b$.
Explicitly, $k+1$ appears in box $(1,k+1)$, on superdiagonal $k$.

\begin{figure}
\centering
\begin{tabular}{ccc}
\begin{ytableau}
1 & 2 & 3 & 4 \\
5 & 6 & 7 & 8 \\
9 & 10 & 11 & 12 \\
13 & 14 & 15 & 16 \\
17 & 18 & 19 \\
20 & 21  \\
\end{ytableau}
\hspace{30pt}
&
\begin{ytableau}
1 & 2 & 3 & \!\textit{\textbf{8}} \\
4 & 5 & 6 & \textbf{19} \\
\!\textit{7} & \!\textit{9} & 10 & \textbf{20} \\
11 & 12 & 13 & \textbf{21} \\
14 & 15 & 16 \\
17 & 18  \\
\end{ytableau}
\hspace{30pt}
&
\begin{ytableau}
1 & 7 & 13 & 18 \\
2 & 8 & 14 & 19 \\
3 & 9 & 15 & 20 \\
4 & 10 & 16 & 21 \\
5 & 11 & 17 \\
6 & 12  \\
\end{ytableau}
\vspace{10pt} \\
(a) \hspace{30pt}
&
(b) \hspace{30pt}
&
(c)
\end{tabular}
\caption{Examples of tableaux from the proof of Theorem~\ref{thm: FK eigs}.
In each case above, $n=20$ and $\lambda = (4^4,3,2)$ has $a=6$, $b=4$, $c=4$, and $d=2$.
In (b), we show the tableau for $k=7$.
}
\label{fig: tableaux exs}
\end{figure}

Next, consider the case where $b-1 \leq k \leq n-c+1$.
We show that
\[
\max \{ m \in \mathbb{Z} : \text{some $T \in \operatorname{Tab}(\lambda)$ has $k+1$ on the $m$th superdiagonal}\} = b-1.
\]
For the upper bound, observe that 
any tableau with shape $\lambda$ has its top-right corner on superdiagonal $b-1$, and this is the largest superdiagonal occupied in any such tableau.
For the lower bound, we describe an explicit tableau $T \in \operatorname{Tab}(\lambda)$ that has $k+1$ on superdiagonal $b-1$.
See Figure~\ref{fig: tableaux exs}(b) for an example of the following.
First, place $k+1$ in the top-right corner by assigning $T_{1,b}=k+1$.
Next, fill in the remainder of the far-right column with $n-c+3,\ldots,n+1$ by assigning $T_{i,b} = n-c+i+1$ whenever $2 \leq i \leq c$.
Finally, assign the remaining digits $\{1,\ldots,k\}\cup\{k+2,\ldots,n-c+2\}$ in order from left to right and then top to bottom, as in a ``row superstandard tableau'', throughout the remaining columns.
To see that $T$ is standard, first observe that the top row increases from left to right since $b-1 < k+1$, rows $2$ through $c$ increase from left to right since 
those entries of the final column are larger than everything in the preceding columns,
and the remaining rows increase from left to right by definition.
Likewise, the first $b-1$ columns increase from top to bottom as an easy consequence of the definition, while the final column increases from top to bottom since $k+1 < n-c+3$.
Overall, $T$ is standard and has $k+1$ on superdiagonal $b-1$, establishing the lower bound.

Finally, consider the case where $k > n-c+1$.
We show that
\[
\max \{ m \in \mathbb{Z} : \text{some $T \in \operatorname{Tab}(\lambda)$ has $k+1$ on the $m$th superdiagonal}\} = n+b-c-k.
\]
For the upper bound, suppose $m \in \mathbb{Z}$ and  some standard tableau $T$ with shape $\lambda$ has $T_{ij} = k+1$ with $m = j-i$.
We first claim that $i \geq c-n+k$.
Indeed, let $e$ be the length of the $j$th column.
Since $c$ is the length of the shortest column, we have $c-i \leq e-i$; since every box below $(i,j)$ in $T$ contains a different number between $k+2$ and $n+1$, we have $e-i \leq n-k$.
Rearranging the inequality $c-i \leq n-k$ proves the claim.
Consequently, $m=j-i \leq b-(c-n+k)$, as desired.
For the lower bound, consider the ``column superstandard tableau'' with shape $\lambda$, which assigns $1,\ldots,n+1$ in order from top to bottom, starting with the first column, then moving on to the second column, and so on, as shown in Figure~\ref{fig: tableaux exs}(c).
It is standard, and $k+1$ appears in the last column since $k+1 > n-c+1$.
Explicitly, $k+1$ appears in the $(c-n+k,b)$ box, on superdiagonal $n+b-c-k$.
This completes the proof of the formula for $\lambda_{\max}(F_K)$.

To prove the formula for $\lambda_{\min}(F_K)$, one could make an argument like the one above.
Instead, we reduce to the case above.
In the following, it will be convenient to decorate our notation for $F_K$ to specify the underlying partition $\lambda$.
Thus, we write $F_K^\lambda$ for the operator $F_K$ in~\eqref{eq: FK}.
To reduce to the case above, let $\lambda' \vdash (n+1)$ be the transpose of $\lambda$, and let $U \in \mathbb{R}^{\operatorname{Tab}(\lambda') \times \operatorname{Tab}(\lambda)}$ be the unitary described in Remark~\ref{rem: transpose}.
Then~\eqref{eq: transpose projections} implies
\[
U F_K^\lambda U^\top
= \sum_{j\in K} U P_j^\lambda U^\top
= \sum_{j\in K} (I - P_j^{\lambda'})
= kI - F_K^{\lambda'}.
\]
In particular, $\lambda_{\min}(F_K^\lambda) = k - \lambda_{\max}(F_K^{\lambda'})$.
Now apply the formula for $\lambda_{\max}(F_K^{\lambda'})$, and note that swapping $\lambda \leftrightarrow \lambda'$ has the effect of swapping $a \leftrightarrow b$ and $c \leftrightarrow d$.
\end{proof}

When we compute $\delta_k(\mathcal{W}_\lambda^c)$ in the proof of Theorem~\ref{thm: Naimark deltas}, the case $k=2$ will pop up as an exception.
We will handle that case with a separate argument based on the following.

\begin{proposition}
\label{prop: RIP coherence}
The second restricted isometry constant is the block coherence; that is,
\[
\delta_2(\mathcal{W}) = \mu(\mathcal{W})
\]
for any sequence $\mathcal{W}$ of $n \geq 2$ subspaces in $\mathbb{R}^d$ with equal rank $r \geq 1$.
\end{proposition}

See the appendix for a proof.
To find the block coherence for $\mathcal{W}_\lambda^c$, we first do it for~$\mathcal{W}_\lambda$.

\begin{lemma}
\label{lem: cross-Gram and coherence}
    Let $\lambda \vdash (n+1) \geq 3$ be depicted by a Young diagram with $b \geq 2$ columns.
    Then
    \[
    \mu(\mathcal{W}_\lambda) = 
    \begin{cases}
        1 & \text{if $b\geq 3$}, \\[3 pt]
        \tfrac{1}{2} & \text{if $b = 2$}.
    \end{cases}
    \]
    Furthermore, write
    \[ \operatorname{Tab}_*(\lambda) 
    := \{ T \in \operatorname{Tab}(\lambda) : T_{1,2} = 2 \}.
    \]
    Then for any $i \neq j$ in $[n]$, there exist isometries $\Phi_i,\Phi_j \in \mathbb{R}^{\operatorname{Tab}(\lambda) \times \operatorname{Tab}_*(\lambda)}$ such that $\Phi_i \Phi_i^\top = P_i^\lambda$, $\Phi_j \Phi_j^\top = P_j^\lambda$, and $(\Phi_i^\top \Phi_j)^\top (\Phi_i^\top \Phi_j) \in \mathbb{R}^{\operatorname{Tab}_*(\lambda) \times \operatorname{Tab}_*(\lambda)}$ is diagonal with
    \[
    (\Phi_i^\top \Phi_j)^\top (\Phi_i^\top \Phi_j) e_T
    = \begin{cases}
    e_T & \text{if }T_{1,3} = 3, \\[3 pt]
    \tfrac{1}{4} e_T & \text{else},
    \end{cases}
    \qquad
    \forall T \in \operatorname{Tab}_*(\lambda).
    \]
\end{lemma}

\begin{proof}
It suffices to prove the ``furthermore'' statement, since 
\[
\big\| \Phi_i^\top \Phi_j \big \|_{\text{op}}
= \lambda_{\max}\big((\Phi_i^\top \Phi_j)^\top (\Phi_i^\top \Phi_j) \big)^{1/2},
\]
and since $b \geq 3$ if and only if there exists $T \in \operatorname{Tab}_*(\lambda)$ with $T_{1,3} = 3$.
(In the forward direction, take $T$ to be the ``row superstandard'' tableau, as in Figure~\ref{fig: tableaux exs}(a).)

Choose any $i \neq j$ in $[n]$.
By Theorem~\ref{thm: r and d}(a), there exists an isometry $\Phi_i \in \mathbb{R}^{\operatorname{Tab}(\lambda) \times \operatorname{Tab}_*(\lambda)}$ with $\Phi_i \Phi_i^\top = P_i^\lambda$.
To find a corresponding isometry $\Phi_j \in \mathbb{R}^{\operatorname{Tab}(\lambda) \times \operatorname{Tab}_*(\lambda)}$, first select $\sigma \in S_{n+1}$ with $\sigma(i) = 3$, $\sigma(j) = 1$, and $\sigma(n+1) = 2$.
Then put $U:= \pi_\lambda(\sigma)$, and observe that 
\[
U P_j^\lambda U^\top
= \tfrac{1}{2} \big[\pi_\lambda(1, 2) + I\big],
\qquad
U P_i^\lambda U^\top
= \tfrac{1}{2} \big[\pi_\lambda(2, 3) + I\big].
\]
By~\eqref{eq: pi 1 2}, $U P_j^\lambda U^\top$ is orthogonal projection onto the subspace with orthonormal basis $\{ e_T : T \in \operatorname{Tab}_*(\lambda) \}$.
Defining $\Psi \in \mathbb{R}^{\operatorname{Tab}(\lambda) \times \operatorname{Tab}_*(\lambda)}$ to be the isometry with $\Psi e_T = e_T$ for every $T \in \operatorname{Tab}_*(\lambda)$, it follows that $\Psi \Psi^\top = U P_j^\lambda U^\top$.
Thus, $\Phi_j := U^\top \Psi$ is an isometry with $\Phi_j \Phi_j^\top = P_j^\lambda$.

Then
\[
(\Phi_i^\top \Phi_j)^\top (\Phi_i^\top \Phi_j)
= \Phi_j^\top P_i^\lambda \Phi_j
= (U \Phi_j)^\top \cdot U P_i^\lambda U^\top \cdot (U \Phi_j)
= \Psi^\top \cdot \tfrac{1}{2} \big[\pi_\lambda(2, 3) + I\big] \cdot \Psi
= \tfrac{1}{2} \big[ \Psi^\top \pi_\lambda(2, 3) \Psi + I \big],
\]
and it suffices to prove
\[
\Psi^\top \pi_\lambda(2, 3) \Psi e_T
= \begin{cases}
e_T & \text{if }T_{1,3} = 3, \\[3 pt]
-\tfrac{1}{2} e_T & \text{else},
\end{cases}
\qquad
\forall T \in \operatorname{Tab}_*(\lambda).
\]
We argue in cases.
If $T \in \operatorname{Tab}_*(\lambda)$ has $T_{1,3} = 3$, then $D_T(3,2) = 1$ in~\eqref{eq: Youngs orthogonal form}, and so 
\[
\Psi^\top \pi_\lambda(2,3) \Psi e_T = \Psi^\top \pi_\lambda(2,3) e_T 
= \Psi^\top e_T
= e_T.
\]
Now suppose $T \in \operatorname{Tab}_*(\lambda)$ and $3$ does not appear in box $(1,3)$.
Since $T_{1,2} = 2$, the only place to put~3 is in box $(2,1)$.
Thus, $D_T(3,2) = -2$ in~\eqref{eq: Youngs orthogonal form}, and so
\[
\pi_\lambda(2,3) \Psi e_T
= \pi_\lambda(2,3) e_T
= -\tfrac{1}{2} e_T + \tfrac{\sqrt{3}}{2} e_{(2,3) T}.
\]
Since $(2,3) T \notin \operatorname{Tab}_*(\lambda)$, it follows that
$\Psi^\top \pi_\lambda(2,3) \Psi e_T = -\tfrac{1}{2} e_T$.
\end{proof}

\begin{remark}
\label{rem: b = 2}
When $\lambda$ is depicted by a Young diagram with $b=2$ columns, Lemma~\ref{lem: cross-Gram and coherence} shows that $\mathcal{W}_\lambda$ is \textit{equi-isoclinic}, meaning there exists a constant $\alpha \geq 0$ such that, for any pair of subspaces in $\mathcal{W}_\lambda$ and any choice of isometries $\Phi_i$ and $\Phi_j$ onto those subspaces, the cross-Gram matrix $\Phi_i^\top \Phi_j$ is $\alpha$ times a unitary.
(Equivalently, all principal angles between pairs of subspaces in $\mathcal{W}_\lambda$ coincide.)
Furthermore, when $\lambda=2^a$ is depicted by a rectangle with $b=2$ columns, Lemma~\ref{lem: cross-Gram and coherence} and Theorem~\ref{thm: tight iff rectangle} imply that $\mathcal{W}_\lambda$ is an \textit{equi-isoclinic tight fusion frame} (EITFF), which is exactly what it sounds like.
Applying Theorem~\ref{thm: r and d} in this case, we find $d_\lambda = \tfrac{1}{a+1}\binom{2a}{a} =: C_a$ is the $a$th \textit{Catalan number}, while $r_\lambda = C_{a-1}$ and $n=2a-1$.
EITFFs with such parameters were constructed in~\cite{FickusIJM:24}, and in fact, one can show that $\mathcal{W}_\lambda$ is equivalent to a construction in Theorem~5.3(ii) of~\cite{FickusIJM:24} when $\lambda = 2^a$.
We omit details.
\end{remark}

\begin{remark}
No choice of $\lambda$ produces a subspace sequence $\mathcal{W}_\lambda$ with block RIP, and in fact, $\delta_3(\mathcal{W}_\lambda) \geq 1$ in every case with $n \geq 3$ and $r_\lambda \neq 0$, as we now explain.
(To clarify, this is a claim about $\mathcal{W}_\lambda$, not a Naimark complement in the case of rectangular $\lambda$.
Theorem~\ref{thm: Naimark deltas} says the latter typically does have block RIP.)
We argue in cases.
Let $b$ be the number of columns in the Young diagram of $\lambda$.
Then $b \geq 2$ by the assumption that $r_\lambda \neq 0$.
If $b\geq 3$, then
\[
\delta_3(\mathcal{W}_\lambda) \geq \delta_2(\mathcal{W}_\lambda) = \mu(\mathcal{W}_\lambda) = 1,
\]
where the first inequality follows from the definitions, the first equality is given by Proposition~\ref{prop: RIP coherence}, and the last equality is given by Lemma~\ref{lem: cross-Gram and coherence}.
Next, the exceptional case $\lambda = 2^2$ is detailed in Example~\ref{ex: 2^2}; computing its Gram matrix shows that $\delta_3(\mathcal{W}_\lambda) = 1$.
Since $n\geq 3$, the only remaining case is that $b=2$ and the Young diagram of $\lambda$ has $a \geq 3$ rows.
Then for any $K \subseteq [n]$ with $|K| = 3$, $\lambda_{\max}(G_K) = \lambda_{\max}(F_K) = 2$ by Theorem~\ref{thm: FK eigs}.
(Note that $n-c+1$ is the length of the first column in the Young diagram of $\lambda$, namely, $a \geq 3$.)
Then Proposition~\ref{prop: deltak} implies $\delta_3(\mathcal{W}_\lambda) \geq 1$.
\end{remark}

Finally, we prove our main result.

\begin{proof}[Proof of Theorem~\ref{thm: Naimark deltas}]
The second equality in~\eqref{eq: tau} follows easily from Theorem~\ref{thm: r and d}(c).
For the rest of the theorem, it suffices to prove~\eqref{eq: Naimark deltas}, from which the ``in particular'' statement follows.
First, $\delta_1(\mathcal{W}_\lambda^c) = 0$ as a simple consequence of the definition, and this agrees with~\eqref{eq: Naimark deltas}.
For the remaining restricted isometry constants, select $k$ with $2 \leq k \leq n$, choose any $K \subseteq [n]$ with $|K| = k$, and let $G_K^c$ be a corresponding partial fusion Gram matrix for $\mathcal{W}_\lambda^c$.
We prove that $\rho(G_K^c - I)$ has the value given by the right-hand side of~\eqref{eq: Naimark deltas}; since this holds for every such $K$, Proposition~\ref{prop: deltak} implies \eqref{eq: Naimark deltas}.

The key to our argument is that
\begin{equation}
\label{eq: rho Naimark partial Gram}
\rho(G_K^c - I) = \tfrac{d_\lambda}{nr_\lambda-d_\lambda}\rho(I-G_K)
= \tau \rho(I-G_K),
\end{equation}
as in~\eqref{eq: Naimark partial Gram},
where $G_K$ is a corresponding partial fusion Gram matrix for $\mathcal{W}_\lambda$.
Our plan is to use the eigenvalues of $F_K$ to compute the nonzero eigenvalues of $G_K$; with the above identity, this will give enough information to compute $\rho(G_K^c - I)$ in all cases besides one exception.

For the exceptional case, suppose $b=2$ and $k=2$.
Then
\begin{equation}
\label{eq: delta2 for b=2}
\delta_2(\mathcal{W}_\lambda^c)
= \tfrac{d_\lambda}{n r_\lambda - d_\lambda} \delta_2(\mathcal{W}_\lambda)
= \tau \mu(\mathcal{W}_\lambda)
= \tfrac{\tau}{2},
\end{equation}
where the first equality follows from~\eqref{eq: rho Naimark partial Gram} and Proposition~\ref{prop: deltak}, the second equality is given by Proposition~\ref{prop: RIP coherence} and~\eqref{eq: tau}, and the third equality applies Lemma~\ref{lem: cross-Gram and coherence}.
This confirms~\eqref{eq: Naimark deltas} in this case.

For the remainder of the proof, we assume $b \geq 3$ or $k \geq 3$.
Recall that 
\[
\rho(G_K^c - I) = \max\{ 1-\lambda_{\min}(G_K^c), \lambda_{\max}(G_K^c) - 1 \}.
\]
To see which is larger, first apply~\eqref{eq: Naimark partial Gram} to obtain
\[
\lambda_{\max}(G_K^c) - 1 = \tau(1 - \lambda_{\min}(G_K))
\]
and
\[
1-\lambda_{\min}(G_K^c) = \tau(\lambda_{\max}(G_K) - 1)
= \tau(\lambda_{\max}(F_K) - 1).
\]
We claim that $\lambda_{\max}(F_K) \geq 2$; then it will follow that
\[
\lambda_{\max}(G_K^c) - 1 
\leq \tau
\leq \tau(\lambda_{\max}(F_K) - 1)
= 1-\lambda_{\min}(G_K^c)
\]
and
\begin{equation}
\label{eq: lambda_min controls}
\rho(G_K^c - I)
= 1-\lambda_{\min}(G_K^c)
= \tau(\lambda_{\max}(F_K) - 1).
\end{equation}
The latter coincides with the right-hand side of~\eqref{eq: Naimark deltas} by Theorem~\ref{thm: FK eigs}.
(When comparing the two, note that $n=ab-1$ and $c=a$.)

To prove the claim, we again argue in cases.
First suppose $b \geq 3$.
Then Theorem~\ref{thm: FK eigs} easily implies $\lambda_{\max}(F_K) \geq 2$, once we recall that $k \geq 2$, $b \geq 3$, $n = ab-1$, and $c=a \geq 1$.
Now suppose $b = 2$.
Then $k \geq 3$ by the assumption above, and so $2a = n+1 \geq k+1 \geq 4$.
Since $\lambda \neq 2^2$, we have $a \geq 3$.
Then Theorem~\ref{thm: FK eigs} again implies $\lambda_{\max}(F_K) \geq 2$, as desired.
\end{proof}

\section{Comparison with other approaches}
\label{sec: comparison}

Now that we know the restricted isometry constants of  $\mathcal{W}_\lambda^c$, we compare their performance with two common approaches: (1) coherence-based certificates of block RIP, and (2) picking subspaces at random.
In each case, we find we do better.

\subsection{Block coherence approaches}

We begin with block coherence.
Throughout this subsection, we fix integers $a\geq 1$ and $b\geq 2$ with $(a,b) \neq (2,2)$ and $n:=ab-1\geq 2$, as in Theorem~\ref{thm: Naimark deltas}, and put $\lambda:=b^a$.
Below, we compare the actual performance of $\mathcal{W}_\lambda^c$ with the best-case Gershgorin estimates for a hypothetical subspace ensemble with the same parameters that achieves the Welch bound~\eqref{eq: Welch}.
Here, $\mathcal{W}_\lambda^c$ is a sequence of $n=ab-1$ subspaces of equal rank $r=r_\lambda$ in ambient dimension $d=nr_\lambda-d_\lambda$, so the Welch bound reads
\[
\mu(\mathcal{W}_\lambda^c) 
\geq \sqrt{ \frac{ d_\lambda }{(nr_\lambda - d_\lambda)(n-1)} }
= \frac{ 1 }{ \sqrt{  \bigl(\tfrac{nr_\lambda}{d_\lambda} - 1 \bigr)(n-1)} }
=\sqrt{ \frac{2}{(ab-a+b-3)(ab-2)} }
=: w_\lambda,
\]
where we have applied Theorem~\ref{thm: r and d}(c).
In the following, we consider three metrics for performance: restricted isometry constants, block sparsity limits, and \textit{spark}.

\subsubsection{Restricted isometry constants}
\begin{figure}
\centering

\begin{minipage}[c]{0.33\textwidth}
\centering
\begin{tikzpicture}[scale=0.75, transform shape]
    \node at (3,5) {\large $\bm{a\geq2,\ b\geq3}$};
    \draw (0,0) -- (5,0);
    \draw (0,0) -- (0,4);
    \draw (0,0) -- (0,-.1);
    \node at (0,-0.3) {$1$};
    \node at (5.3,0) {$k$};
    \draw (1.5,-0.1) -- (1.5,0.1);
    \node at (1.5,-0.3) {$b-1$};
    \draw (4,-0.1) -- (4,0.1);
    \node at (4,-0.3) {$a(b-1)$};
    \draw (-0.1,2.75) -- (0.1,2.75);
    \node at (-0.3,2.75) {$1$};
    \draw[very thick, color = gray] (0,0.035) -- (1.5,1.535);
    \draw[thick, color = gray] (1.5,1.535) -- (3.5,3.535);
    \node[color=gray] at (3.25,3.75) {$\mu(k-1)$};
    \draw[thick, color=red] (0,0) -- (4.25,3.25);
    \node[color=red] at (4.75,3.5) {$w_\lambda(k-1)$};
    \draw[thick,color=blue] (0,0) -- (1.5,1.5) -- (4,2.75) -- (5,2.75);
    \node[color=blue] at (5.3,2.75) {$\delta_k$};
    \filldraw[green!70!black, fill=green!70!black] (1.5,1.5) circle (.1);
    \filldraw[orange, fill=orange] (4,2.75) circle (.1);
\end{tikzpicture}
\end{minipage}
\begin{minipage}[c]{0.33\textwidth}
\centering
\begin{tikzpicture}[scale=0.75, transform shape]
    \node at (3,5) {\large $\bm{b=2}$};
    \draw (0,0) -- (5,0);
    \draw (0,0) -- (0,4);
    \draw (0,0) -- (0,-.1);
    \node at (0,-0.3) {$1$};
    \node at (5.3,0) {$k$};
    \draw (4,-0.1) -- (4,0.1);
    \node at (4,-0.3) {$a$};
    \draw (-0.1,2.75) -- (0.1,2.75);
    \node at (-0.3,2.75) {$1$};
    \draw[very thick, color=gray] (0,0.07) -- (5 - .03, 3.4375 + 0.04);    
    \node[color=gray] at (4.25,3.75) {$\mu(k-1)$};
    \draw[thick, color=red] (0,0.035) -- (5 - .0175, 3.4375 + 0.0175);
    \node[color=red] at (5.75,3.25) {$w_\lambda(k-1)$};
    \draw[thick, color=blue] (0,0) -- (4,2.75);
    \draw[thick, color=blue] (4,2.75) -- (5,2.75);
    \node[color=blue] at (5.3,2.75) {$\delta_k$};
    \filldraw[green!70!black, fill=green!70!black] (0,0) circle (.1);
    \filldraw[orange, fill=orange] (4,2.75  + 0.035) circle (.1);
\end{tikzpicture}
\end{minipage}
\begin{minipage}[c]{0.32\textwidth}
\centering
\begin{tikzpicture}[scale=0.75, transform shape]
    \node at (3,5) {\large $\bm{a=1}$};
    \draw (0,0) -- (5,0);
    \draw (0,0) -- (0,4);
    \draw (0,0) -- (0,-.1);
    \node at (0,-0.3) {$1$};
    \node at (5.3,0) {$k$};
    \draw (5,-0.1) -- (5,0.1);
    \node at (5,-0.3) {$n$};
    \draw (-0.1,2.75) -- (0.1,2.75);
    \node at (-0.3,2.75) {$1$};
    \draw[very thick, color=gray] (0,0.07) -- (5 - 0.03, 2.75 + 0.05);    
    \node[color=gray] at (4.925,3.25) {$\mu(k-1)$};
    \draw[thick, color=red] (0,0.035) -- (5 - .0175, 2.75 + 0.0175);
    \node[color=red] at (4.8,2) {$w_\lambda(k-1)$};
    \draw[thick, color=blue] (0,0) -- (5,2.75);
    \node[color=blue] at (5.4,2.75) {$\delta_k$};
    \filldraw[green!70!black, fill=green!70!black] (5 - .0175, 2.75  + 0.0175) circle (.1);
    \filldraw[orange, fill=orange] (5 - .0175, 2.75  + 0.0175) circle (.05);
\end{tikzpicture}
\end{minipage}

\caption{For $\lambda=b^a$, compare the actual restricted isometry constants of $\mathcal{W}_\lambda^c$ (blue) with Gershgorin's estimate for $\mathcal{W}_\lambda^c$ itself (gray) and for a hypothetical ensemble with the same parameters that achieves the Welch bound (red).
\textbf{Left:}~When $a\geq 2$ and $b\geq 3$, improvement over best-case Gershgorin happens somewhere between the green dot at $k=b-1$ and the orange dot at $k=a(b-1)$, as explained in Remark~\ref{rem: evaluate deltas general case}.
\textbf{Middle:}~When $b=2$, the green dot slides all the way to the left at $k=1$.
\textbf{Right:}~When $a=1$, the green and orange dots both slide all the way to the right at $k=n$.
}
\label{fig: deltas}

\end{figure}
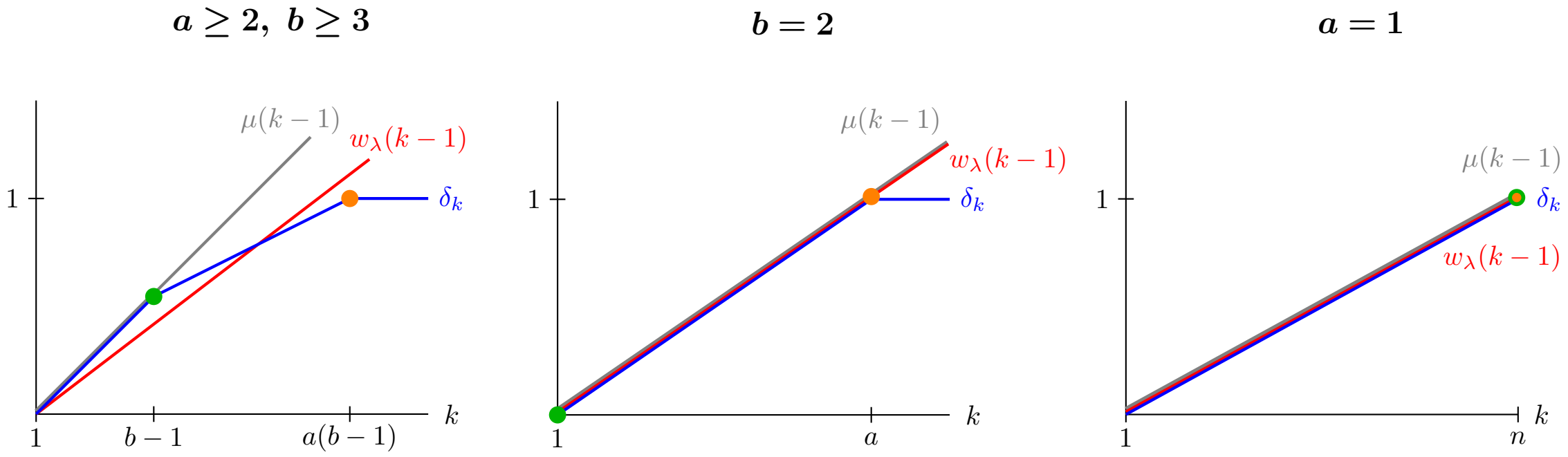

Recalling the Gershgorin estimate~\eqref{eq: Gershgorin}, we compare  $\delta_k(\mathcal{W}_\lambda^c)$ with $(k-1)w_\lambda$.
Figure~\ref{fig: deltas} shows what happens for different values of $a$ and $b$.
There are a few cases where we do not beat Gershgorin.

\begin{example}
Suppose $b=2$, like in Remark~\ref{rem: b = 2}.
This is the middle picture in Figure~\ref{fig: deltas}.
Here, $\mathcal{W}_\lambda^c$ achieves the Welch bound since Proposition~\ref{prop: RIP coherence} and~\eqref{eq: delta2 for b=2} give
\begin{equation}
\label{eq: block coherence b=2}
\mu(\mathcal{W}_\lambda^c) = \delta_2(\mathcal{W}_\lambda^c) 
= \tfrac{\tau}{2}
= \tfrac{1}{a-1}
= w_\lambda.
\end{equation}
We exactly match the best-case Gershgorin estimate whenever $k\leq a$ since then Theorem~\ref{thm: Naimark deltas} gives
\[
\delta_k(\mathcal{W}_\lambda^c) 
= \tfrac{\tau}{2}(k-1) 
= w_\lambda(k-1).
\]
(In the forbidden case $a=b=2$ of Theorem~\ref{thm: Naimark deltas}, use~\eqref{eq: block coherence b=2} instead.)
The larger values $k > a$ are not interesting since then $\delta_k(\mathcal{W}_\lambda^c)\geq 1$.
\end{example}

\begin{example}
Suppose $a=1$, like in Example~\ref{ex: a=1}. 
This is the picture on the right in Figure~\ref{fig: deltas}.
Here, $\mathcal{W}_\lambda^c$ is a regular simplex of $n$ lines in $\mathbb{R}^{n-1}$.
The Welch bound is achieved, as seen from Proposition~\ref{prop: RIP coherence} and Theorem~\ref{thm: Naimark deltas}:
\[
\mu(\mathcal{W}_\lambda^c) = \delta_2(\mathcal{W}_\lambda^c) 
= \tau
= \tfrac{1}{b-2}
= w_\lambda.
\]
We exactly match the best-case Gershgorin estimate for all $k \in [n]$, as seen from Theorem~\ref{thm: Naimark deltas}:
\[
\delta_k(\mathcal{W}_\lambda^c) 
= \tau(k-1) 
= w_\lambda(k-1) .
\]
\end{example}

In the remaining cases, we do beat best-case Gershgorin.

\begin{figure}
    \centering
    \includegraphics[width=0.65\linewidth]{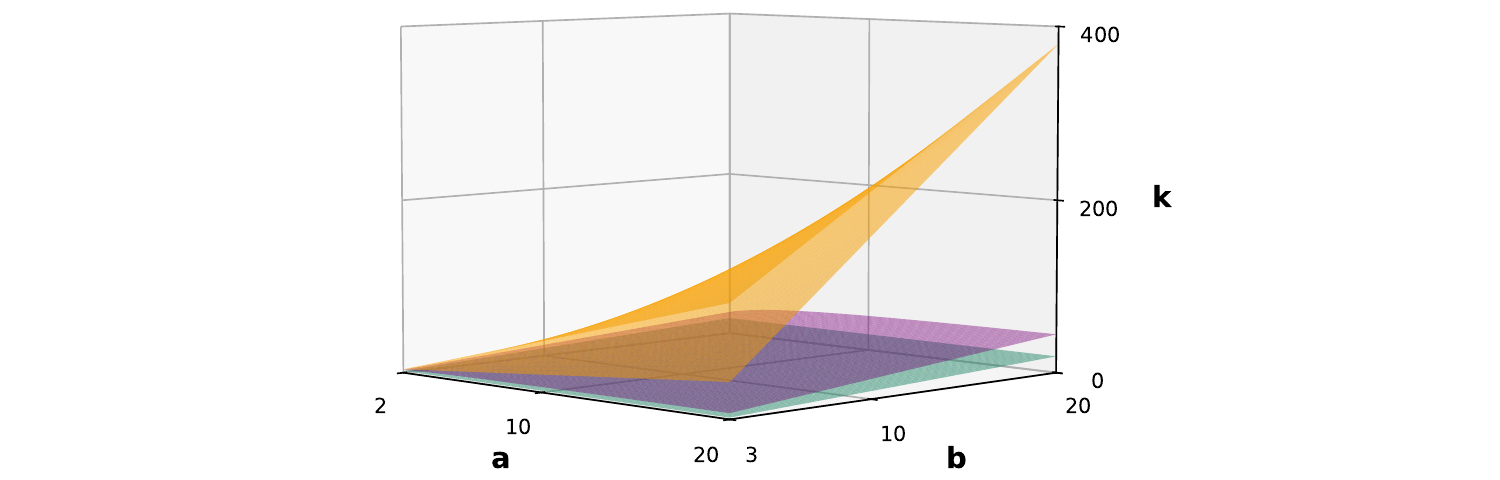}
    \caption{
    When $a \geq 2$ and $b\geq 3$, there are many values of $k$ for which $\delta_k(\mathcal{W}_\lambda^c)$ beats the best-case Gershgorin estimate.
    Referring to the picture on the left in Figure~\ref{fig: deltas}, we plot the locations of the green dot $k=b-1$, the intersection of the red and blue lines (shown in purple above), and the orange dot $k=a(b-1)$, all as functions of $(a,b)$.
    Improvement over best-case Gershgorin happens whenever $k$ falls between the purple and the orange.
    An interactive version of this figure is available online~\cite{IversonM:ExactRIP}.
    }
    \label{fig: lots of good k}
\end{figure}

\begin{remark}
\label{rem: evaluate deltas general case}
Suppose $a \geq 2$ and $b\geq 3$, like in the picture on the left in Figure~\ref{fig: deltas}.
The three pieces of the blue line depicting $\delta_k(\mathcal{W}_\lambda^c)$ line up with the three cases in the formula~\eqref{eq: Naimark deltas}.
In the first case where $k < b-1$, we match Gershgorin's estimate since Theorem~\ref{thm: Naimark deltas} and Proposition~\ref{prop: RIP coherence} give
\[
\delta_k(\mathcal{W}_\lambda^c) = \tau(k-1) 
= (k-1)\delta_2(\mathcal{W}_\lambda^c) 
= (k-1)\mu(\mathcal{W}_\lambda^c).
\]
The third case where $k > a(b-1)$ is not interesting since then $\delta_k(\mathcal{W}_\lambda^c) = 1$.
That leaves the second case where $b-1 \leq k \leq a(b-1)$.
Here the slope of the blue line is~$\tfrac{\tau}{2}$, and it is not hard to show this is less than the slope $w_\lambda$ of the red line depicting the best-case Gershgorin estimate.
One can show the blue line always drops below the red line before the orange dot at $k=a(b-1)$ where $\delta_k(\mathcal{W}_\lambda^c)$ reaches~1.
Specifically, $\delta_k(\mathcal{W}_\lambda^c)<1$ is strictly less than the best-case Gershgorin estimate $(k-1)w_\lambda$ if and only if
\begin{equation}
\label{eq: good k}
\frac{a(b+1)+\sqrt{2(ab-a+b-3)(ab-2)}}{a+2} < k < a(b-1).
\end{equation}
(The reader who wants details can ask AI, which seems to find the algebra easy.)
When $(a,b) \neq (2,3)$, one can show some integer $k \in [n]$ satisfies both inequalities above, for instance, $k=a(b-1)-1$.
In fact, there are usually many such $k\in [n]$, as seen by plotting the lower and upper bounds of~\eqref{eq: good k} as functions of $(a,b)$, like in Figure~\ref{fig: lots of good k}.
\end{remark}

The asymptotics of~\eqref{eq: good k} are annoying to discern because our construction has two parameters, $a$ and $b$.
For simplicity, we now focus on a few subfamilies that eliminate one parameter.
Motivated by Figure~\ref{fig: lots of good k}, we consider three (plausibly extreme) examples: $b=3$, $a=2$, and $b=a+1$.

\begin{example}
When $b=3$ and $a \geq 2$, \eqref{eq: good k} says $\delta_k(\mathcal{W}_\lambda^c)<1$ improves on best-case Gershgorin if and only if 
\[
\frac{4a+2\sqrt{3a^2-2a}}{a+2} < k < 2a.
\]
That happens for a lot of values of $k$ since the upper bound is linear in $a$ but the lower bound is nearly constant.
The improvement is roughly a constant factor: 
\[
\frac{\delta_k(\mathcal{W}_\lambda^c)}{(k-1)w_\lambda} 
= \tfrac{k}{k-1}\sqrt{\tfrac{3}{4}-\tfrac{1}{2a}}
\approx \tfrac{\sqrt{3}}{2} \approx 0.8660
\]
for $k$ in the above interval, as a consequence of Theorem~\ref{thm: Naimark deltas}.
\end{example}

\begin{example}
When $a=2$ and $b \geq 3$, \eqref{eq: good k} says $\delta_k(\mathcal{W}_\lambda^c)<1$ improves on best-case Gershgorin if and only if 
\[
\frac{b+1 + \sqrt{(3b - 5)(b-1)}}{2} < k < 2(b-1).
\]
The lower bound is roughly linear with slope $\tfrac{1+\sqrt{3}}{2} \approx 1.3660$.
Improvement is no more than a constant factor: for $k$ in the above interval, Theorem~\ref{thm: Naimark deltas} implies
\[
\frac{\delta_k(\mathcal{W}_\lambda^c)}{(k-1)w_\lambda}
=\frac{k+b-3}{3b-5}\cdot \frac{\sqrt{3b^2-8b+5}}{k-1},
\]
and when $k \approx 2(b-1)$ (i.e., near the orange dot in Figure~\ref{fig: deltas}), the fraction is roughly $\frac{\sqrt{3}}{2} \approx 0.8660$.
\end{example}

\begin{example}
When $b=a+1 \geq 4$, \eqref{eq: good k} says $\delta_k(\mathcal{W}_\lambda^c)<1$ beats the best-case Gershgorin estimates if and only if
\[
a + \sqrt{2}(a-1) = (\sqrt{2}+1)a - \sqrt{2} < k < a^2,
\]
in which case Theorem~\ref{thm: Naimark deltas} implies
\[
\frac{\delta_k(\mathcal{W}_\lambda^c)}{(k-1)w_\lambda}
= \frac{k+a-2}{\sqrt{2}(k-1)}.
\]
This is roughly $\tfrac{1}{\sqrt{2}} \approx 0.7071$ when $k \gg a$, which is possible since we only require $k < a^2$.
\end{example}

\subsubsection{Block sparsity limits}

With applications in mind, we now consider the block sparsity limit $k_\delta(\mathcal{W}_\lambda^c)$ from~\eqref{eq: sparsity limit}.
Looking at Figure~\ref{fig: deltas}, we are most interested in the case where $\delta$ lands between the green and orange dots, i.e., $1 \geq \delta > \delta_{b-1}(\mathcal{W}_\lambda^c) = \tfrac{2b-4}{ab-a+b-3}$.
In this range, Corollary~\ref{cor: block sparsity limits} gives
\[
k_\delta(\mathcal{W}_\lambda^c) 
= \bigl\lceil \delta (ab-a+b-3)-b+2 \bigr\rceil
\qquad
\forall \delta \in \bigl( \tfrac{2b-4}{ab-a+b-3}, 1 \bigr].
\]
By comparison, for any subspace ensemble with the same parameters as $\mathcal{W}_\lambda^c$, the Gershgorin lower bound~\eqref{eq: Gershgorin lower} for the block sparsity limit cannot exceed
\[
\left\lceil \frac{\delta}{w_\lambda} \right\rceil 
= \left\lceil \delta \sqrt{\frac{(ab-a+b-3)(ab-2)}{2}} \right\rceil.
\]
In many (but not all) cases, our performance is better.

\begin{example}
When $b=3$ and $\delta \in (\tfrac{1}{a},1]$, we have 
\[
k_\delta(\mathcal{W}_\lambda^c) = \lceil 2a \delta -1 \rceil,
\qquad
\left\lceil \frac{\delta}{w_\lambda} \right\rceil = \Bigl\lceil \delta \sqrt{3a^2-2a} \Bigr\rceil,
\]
so we improve the best-case Gershgorin estimate by roughly a factor of $2/\sqrt{3} \approx 1.1547$.
\end{example}

\begin{example}
\label{ex: block sparsity a=2}
When $a=2$ and $\delta \in \bigl( \tfrac{2b-4}{3b-5}, 1 \bigr]$, we have 
\[
k_\delta(\mathcal{W}_\lambda^c) = \lceil \delta(3b-5)-b+2 \rceil,
\qquad
\left\lceil \frac{\delta}{w_\lambda} \right\rceil = \Bigl\lceil \delta \sqrt{3b^2-8b+5} \Bigr\rceil.
\]
For fixed $\delta$, each expression is roughly linear in $b$.
The slope for $k_\delta(\mathcal{W}_\lambda^c)$ is bigger than the slope for $\left\lceil \frac{\delta}{w_\lambda} \right\rceil$ when $3\delta-1 > \sqrt{3}\delta$, that is, $\delta > \tfrac{1}{3-\sqrt{3}} \approx 0.7887$.
This is not meaningful improvement since applications typically require $\delta \leq 1/\sqrt{2} \approx 0.7071$.
\end{example}

\begin{example}
When $b=a+1$ and $\delta \in \bigl( \tfrac{2}{a+2}, 1 \bigr]$, we have
\[
k_\delta(\mathcal{W}_\lambda^c) = \lceil \delta(a^2+a-2)-a+1 \rceil,
\qquad
\left\lceil \frac{\delta}{w_\lambda} \right\rceil = \left\lceil \frac{\delta(a^2+a-2)}{\sqrt{2}} \right\rceil,
\]
so we improve the best-case Gershgorin estimate by roughly a factor of $\sqrt{2} \approx 1.4142$.
\end{example}

\begin{remark}
\label{rem: bottleneck}
Perhaps surprisingly, $k_\delta(\mathcal{W}_\lambda^c)$ is roughly a constant factor of $n=ab-1$ in all three examples above, and so is $\left \lceil \tfrac{\delta}{w_\lambda} \right \rceil$.
In this sense, we could not hope to beat the best-case Gershgorin estimate by more than a constant factor.
This is a consequence of our subspace parameters $(d,r,n)$, which have the undesirable feature that $\tfrac{nr}{d} \to 1$ for any infinite sequence of cases $(a,b)$ of our construction.
To see how this is relevant for block sparsity limits, imagine another family of subspace ensembles with varying parameters $d,r,n$.
If $n \to \infty$ and it holds that $\tfrac{nr}{d}>1+\varepsilon$ for some fixed $\varepsilon > 0$, then even in the best-case scenario of Welch-bound equality, the Gershgorin upper bound~\eqref{eq: Gershgorin} reads
\[
\delta_k(\mathcal{W}) \leq (k-1)\sqrt{ \frac{\tfrac{r}{d}-\tfrac{1}{n}}{1-\tfrac{1}{n}} }
\asymp (k-1)\sqrt{r/d},
\]
and the corresponding lower bound~\eqref{eq: Gershgorin lower} reads $k_\delta(\mathcal{W}) \gtrsim \sqrt{d/r}$ for fixed $\delta$.
We blow past this ``square root bottleneck'' only because we are not bound by it.
(See~\cite{KummerleM:26} for a recent advancement that beats the square root bottleneck while compressing.)
\end{remark}

\subsubsection{Spark}

Last, we consider a measure of linear independence.
Specifically, the \textbf{spark} of a linearly dependent subspace sequence $\mathcal{W}=\{W_j\}_{j=1}^n$ is the length of its smallest linearly dependent subsequence $\{W_j\}_{j\in K}$, where linear dependence means there exist $w_j \in W_j$\ such that $\sum_j w_j = 0$ and some $w_i \neq 0$.
Spark is relevant for block compressed sensing, since if $\operatorname{spark}(\mathcal{W})\geq 2k+1$ (i.e., if every subsequence of length at most $2k$ is linearly independent), then an easy exercise shows the fusion synthesis matrix $\Phi$ is injective on the set of block $k$-sparse vectors.
In fact, spark can be viewed as a coarse measure of block RIP: if some subsequence $\{W_j\}_{j\in K}$ is linearly dependent, then  $\ker \Phi_K=\ker G_K$ is nontrivial and $\delta_{|K|}(\mathcal{W}) \geq \rho(G_K-I) \geq 1$.
In particular, 
\begin{equation}
\label{eq: spark vs k1}
\operatorname{spark}(\mathcal{W}) 
\geq \min\{ k : \delta_k(\mathcal{W}) \geq 1 \} 
= 1 + \max\{ k : \delta_k(\mathcal{W}) < 1 \} 
= 1+k_1(\mathcal{W}).
\end{equation}
For our construction, this bound is tight.

\begin{theorem}
Choose any $a \geq 1$ and $b \geq 2$ with $n:=ab-1\geq 2$, and put $\lambda = b^a$.
Then for any $k$, $\delta_k(\mathcal{W}_\lambda^c) \geq 1$ if and only if $\mathcal{W}_\lambda^c$ contains a linearly dependent subsequence of length $k$.
In particular,
\[
\operatorname{spark}(\mathcal{W}_\lambda^c) 
= 1+k_1(\mathcal{W}_\lambda^c) 
= a(b-1).
\]
\end{theorem}

\begin{proof}
First, consider the exceptional case where $a=b=2$, like in Example~\ref{ex: 2^2 W^c}. 
Then $\mathcal{W}_\lambda^c$ consists of three copies of $\mathbb{R}$ as subspaces of $\mathbb{R}$, so it contains $k$ linearly dependent subspaces if and only if $k \in \{2,3\}$.
Meanwhile, a direct computation like in Example~\ref{ex: 2^2 W^c} shows $\delta_1(\mathcal{W}_\lambda^c)=0$, $\delta_2(\mathcal{W}_\lambda^c)=1$, and $\delta_3(\mathcal{W}_\lambda^c)=2$.
By opening the definitions, it is easy to see the theorem holds in this case.

Now assume $(a,b) \neq (2,2)$, so that the hypotheses of Theorem~\ref{thm: Naimark deltas} are satisfied.
By the discussion above and Corollary~\ref{cor: block sparsity limits}, it suffices to show that $\delta_k(\mathcal{W}_\lambda^c) \geq 1$ only if some subsequence of length $k$ is linearly dependent, so that 
\[
\operatorname{spark}(\mathcal{W}_\lambda^c) 
\leq \min\{ k : \delta_k(\mathcal{W}_\lambda^c) \geq 1 \} 
= 1 + \max\{ k : \delta_k(\mathcal{W}_\lambda^c) < 1 \} 
= 1+k_1(\mathcal{W}_\lambda^c)
= a(b-1).
\]
Indeed, suppose $\delta_k(\mathcal{W}_\lambda^c) \geq 1$ for some $k \in [n]$.
By Theorem~\ref{thm: Naimark deltas}, it follows that $k \geq a(b-1)$.
(Indeed, for any $k < a(b-1)$, we have $\delta_k(\mathcal{W}_\lambda^c) < \delta_{a(b-1)}(\mathcal{W}_\lambda^c)=1$.)
Together with our other assumptions, this implies $k \geq 3$ or $b \geq 3$ since $a(b-1)<3$ only if $(a,b)=(1,3)$.
Hence, we may apply~\eqref{eq: lambda_min controls} to conclude that any $K \subseteq [n]$ with $|K|=k$ satisfies
\[
1 \leq \delta_k(\mathcal{W}_\lambda^c) 
= \rho(G_K^c-I)
= 1 - \lambda_{\min}(G_K^c).
\]
That is, $\lambda_{\min}(G_K^c) \leq 0$, with equality since $G_K^c$ is positive semidefinite.
Letting $\Psi_K$ 
be a partial fusion synthesis matrix with 
$\Psi_K^\top \Psi_K = G_K^c$,
it follows that 
$\ker \Psi_K = \ker \Psi_K^\top \Psi_K = \ker G_K^c$
is nontrivial, and the subsequence indexed by $K$ is linearly dependent.
\end{proof}

To compare the actual spark with a coherence certificate, consider the Gershgorin estimate obtained by combining~\eqref{eq: Gershgorin lower} and~\eqref{eq: spark vs k1}:
\[
\operatorname{spark}(\mathcal{W}) \geq 1+k_1(\mathcal{W}) 
\geq 1 + \biggl \lceil \frac{1}{\mu(\mathcal{W})} \biggr \rceil
\]
whenever $\mathcal{W}$ is linearly dependent (so that in particular $k_1(\mathcal{W})<n$).
This is called the ``coherence bound for spark'' in~\cite{IversonO:25}.
For any subspace ensemble with the same parameters as $\mathcal{W}_\lambda^c$, the coherence bound for spark cannot exceed
\[
1+\left \lceil 1/w_\lambda \right \rceil
= \left\lceil 1+\sqrt{\frac{(ab-a+b-3)(ab-2)}{2}} \right\rceil.
\]
One can show this is strictly less than $\operatorname{spark}(\mathcal{W}_\lambda^c) = a(b-1)$ whenever $(a-1)(b-2) \geq 5$.
(The interested reader can ask AI for details on the algebra, which it seems to find easy.)

\begin{example}
When $b=3$, we have
\[
\operatorname{spark}(\mathcal{W}_\lambda^c) = 2a,
\qquad
1+\left \lceil 1/w_\lambda \right \rceil 
= \left \lceil 1 + \sqrt{3a^2-2a} \right \rceil,
\]
so we beat the best-case Gershgorin estimate by about a constant factor of $2/\sqrt{3} \approx 1.1547$.
\end{example}

\begin{example}
When $a=2$, we have
\[
\operatorname{spark}(\mathcal{W}_\lambda^c) = 2b-2=n-1,
\qquad
1+\left \lceil 1/w_\lambda \right \rceil 
= \left \lceil 1+\sqrt{3b^2-8b+5} \right \rceil,
\]
so we again improve by around a factor of $2/\sqrt{3} \approx 1.1547$.
Comparing with Example~\ref{ex: block sparsity a=2}, we notice something subtle: while $\operatorname{spark}(\mathcal{W}_\lambda^c) = k_1(\mathcal{W}_\lambda^c)+1$ beats the best-case Gershgorin estimate, $k_\delta(\mathcal{W}_\lambda^c)$ usually does not.
\end{example}

\begin{example}
When $b=a+1$, we have
\[
\operatorname{spark}(\mathcal{W}_\lambda^c) = a^2,
\qquad
1+\left \lceil 1/w_\lambda \right \rceil 
= 1+\left \lceil \frac{a^2+a-2}{\sqrt{2}} \right \rceil,
\]
so we beat best-case Gershgorin by roughly a factor of $\sqrt{2} \approx 1.4142$.
\end{example}

\subsection{Random subspaces}

\begin{table}[htb!]
\centering
\begin{minipage}[t]{0.49\textwidth}
\vspace{0pt}
\centering
\footnotesize
\begin{tabular}{ccc|cc|ccc}
$\mathbf{d}$ & $\mathbf{r}$ & $\mathbf{n}$ & $\mathbf{a}$ & $\mathbf{b}$ & $\mathbf{k}$ & \textbf{random} & \textbf{us} \\ 
\hline\hline
5 & 2 & 5 & 3 & 2 & 2 & 0.831 & 0.500 \\
&&&&& 3 & 1.287 & 1.000 \\
\hline
21 & 5 & 7 & 4 & 2 & 2 & 0.788 & 0.333 \\
&&&&& 3 & 1.290 & 0.667 \\
&&&&& 4 & 1.670 & 1.000 \\
\hline
84 & 14 & 9 & 5 & 2 & 2 & 0.727 & 0.250 \\
&&&&& 3 & 1.200 & 0.500 \\
&&&&& 4 & 1.600 & 0.750 \\
&&&&& 5 & 1.938 & 1.000 \\
\hline
210 & 28 & 9 & 2 & 5 & 2 & 0.667 & 0.200 \\
&&&&& 3 & 1.090 & 0.400 \\
&&&&& 4 & 1.436 & 0.600 \\
&&&&& 5 & 1.733 & 0.700 \\
&&&&& 6 & 1.989 & 0.800 \\
&&&&& 7 & 2.227 & 0.900 \\
&&&&& 8 & 2.431 & 1.000 \\
\hline
858 & 90 & 11 & 2 & 6 & 2 & 0.613 & 0.154 \\
&&&&& 3 & 0.977 & 0.308 \\
&&&&& 4 & 1.284 & 0.462 \\
&&&&& 5 & 1.556 & 0.615 \\
&&&&& 6 & 1.798 & 0.692 \\
&&&&& 7 & 2.029 & 0.769 \\
&&&&& 8 & 2.240 & 0.846 \\
&&&&& 9 & 2.431 & 0.923 \\
&&&&& 10 & 2.613 & 1.000 \\
\hline
1848 & 210 & 11 & 4 & 3 & 2 & 0.634 & 0.250 \\
&&&&& 3 & 1.015 & 0.375 \\
&&&&& 4 & 1.336 & 0.500 \\
&&&&& 5 & 1.621 & 0.625 \\
&&&&& 6 & 1.881 & 0.750 \\
&&&&& 7 & 2.129 & 0.875 \\
&&&&& 8 & 2.355 & 1.000 \\
\hline
\end{tabular}
\end{minipage}
\hfill
\begin{minipage}[t]{0.49\textwidth}
\vspace{0pt}
\centering
\footnotesize
\begin{tabular}{ccc|cc|ccc}
$\mathbf{d}$ & $\mathbf{r}$ & $\mathbf{n}$ & $\mathbf{a}$ & $\mathbf{b}$ & $\mathbf{k}$ & \textbf{random} & $\textbf{us}$ \\ 
\hline\hline
10 & 3 & 5 & 2 & 3 & 2 & 0.741 & 0.500 \\
&&&&& 3 & 1.209 & 0.750 \\
&&&&& 4 & 1.426 & 1.000 \\
\hline
49 & 9 & 7 & 2 & 4 & 2 & 0.726 & 0.286 \\
&&&&& 3 & 1.211 & 0.571 \\
&&&&& 4 & 1.544 & 0.714 \\
&&&&& 5 & 1.860 & 0.857 \\
&&&&& 6 & 2.065 & 1.000 \\
\hline
126 & 21 & 8 & 3 & 3 & 2 & 0.728 & 0.333 \\
&&&&& 3 & 1.203 & 0.500 \\
&&&&& 4 & 1.590 & 0.667 \\
&&&&& 5 & 1.932 & 0.833 \\
&&&&& 6 & 2.192 & 1.000 \\
\hline
330 & 42 & 11 & 6 & 2 & 2 & 0.664 & 0.200 \\
&&&&& 3 & 1.078 & 0.400 \\
&&&&& 4 & 1.421 & 0.600 \\
&&&&& 5 & 1.736 & 0.800 \\
&&&&& 6 & 2.011 & 1.000 \\
\hline
1287 & 132 & 13 & 7 & 2 & 2 & 0.608 & 0.167 \\
&&&&& 3 & 0.971 & 0.333 \\
&&&&& 4 & 1.272 & 0.500 \\
&&&&& 5 & 1.540 & 0.667 \\
&&&&& 6 & 1.787 & 0.833 \\
&&&&& 7 & 2.015 & 1.000 \\
\hline
2310 & 252 & 11 & 3 & 4 & 2 & 0.623 & 0.200 \\
&&&&& 3 & 0.995 & 0.400 \\
&&&&& 4 & 1.305 & 0.500 \\
&&&&& 5 & 1.583 & 0.600 \\
&&&&& 6 & 1.840 & 0.700 \\
&&&&& 7 & 2.078 & 0.800 \\
&&&&& 8 & 2.303 & 0.900 \\
&&&&& 9 & 2.513 & 1.000 \\
\hline
\end{tabular}
\end{minipage}
\caption{
Our construction does better than picking subspaces at random, as evidenced by the data above.
For each row in the table, put $\lambda = b^a$ and consider the subspace ensemble $\mathcal{W}_\lambda^c$, which is a Naimark complement of $\mathcal{W}_\lambda$ from Definition~\ref{defn: involution construction}.
Here, $\mathcal{W}_\lambda^c$ consists of $n$ subspaces with rank $r$ in ambient dimension $d$.
For the given value of $k$, the column labeled ``us'' reports the $k$th restricted isometry constant $\delta_k(\mathcal{W}_\lambda^c)$, as computed exactly in Theorem~\ref{thm: Naimark deltas}.
By comparison, the column labeled ``random'' reports the minimum value of the $k$th restricted isometry constant from 10,000 random draws of $n$ subspaces with rank $r$ in ambient dimension $d$.
In every case, our construction does better than random.
}
\label{tbl: random}
\end{table}

In practice, it is common to pick subspaces at random.
To compare our performance with this approach, we ran an experiment, the results of which are summarized in Table~\ref{tbl: random}.
To begin, we enumerated all values of $a,b\geq 2$ for which $\lambda=b^a \neq 2^2$ gives an ensemble $\mathcal{W}_\lambda^c$ consisting of $n$ subspaces with rank $r$ in ambient dimension $d$, such that $\max\{d,nr\}<3000$.
Next, for each such parameter set $(d,r,n)$, we generated 10,000 instances of a random sequence of $n$ subspaces with rank $r$ in $\mathbb{R}^d$.
Specifically, each subspace in the sequence was obtained independently as the image of a random $d\times r$ matrix with Gaussian entries in $N(0,1)$.
Finally, we computed the restricted isometry constants for each such sequence, and recorded the minimum after 10,000 draws.
(This was computationally tractable since $n$ was always small.)
Table~\ref{tbl: random} shows the results and compares them with our exact restricted isometry constants from Theorem~\ref{thm: Naimark deltas}.
In every case, our deterministic construction did much better than random.

\section{(Non)use of AI}
\label{sec: AI}

This paper is mostly a human product.
We found the main results in Sections~\ref{sec: subspaces of a partition} and~\ref{sec: explicit RIP} ourselves, in the fall of 2025 and spring of 2026, before AI got good at math.
Furthermore, we wrote the text ourselves, with AI use limited to: literature review, algebra in Section~\ref{sec: comparison}, creating Figure~\ref{fig: lots of good k}, coding help for the calculations in Table~\ref{tbl: random}, creating the ancillary matrix files, and review of a near-final draft.

\section*{Acknowledgments}
JWI was supported by NSF DMS 2220301.
The authors thank Dustin Mixon for insightful comments and lively discussion (as always).
They also thank Laura Zinnel for helping finish the eigenvalue computations behind Table~\ref{tbl: random} before the heat death of the universe (but more importantly, before JM's PhD defense).

\bigskip

\bibliographystyle{abbrv}
\bibliography{refs}

@article{AlexeevCM:12,
  author   = {Alexeev, Boris and Cahill, Jameson and Mixon, Dustin G.},
  title    = {Full spark frames},
  journal  = {J. Fourier Anal. Appl.},
  fjournal = {Journal of Fourier Analysis and Applications},
  volume   = {18},
  number   = {6},
  pages    = {1167--1194},
  year     = {2012},
  doi      = {10.1007/s00041-012-9235-4}
}

@article{AyazDR:16,
  author   = {Ayaz, Ula{\c{s}} and Dirksen, Sjoerd and Rauhut, Holger},
  title    = {Uniform recovery of fusion frame structured sparse signals},
  journal  = {Appl. Comput. Harmon. Anal.},
  fjournal = {Applied and Computational Harmonic Analysis},
  volume   = {41},
  number   = {2},
  pages    = {341--361},
  year     = {2016},
  doi      = {10.1016/j.acha.2016.03.006}
}

@article{BandeiraDMS:13,
  author   = {Bandeira, Afonso S. and Dobriban, Edgar and
              Mixon, Dustin G. and Sawin, William F.},
  title    = {Certifying the restricted isometry property is hard},
  journal  = {IEEE Trans. Inform. Theory},
  fjournal = {IEEE Transactions on Information Theory},
  volume   = {59},
  number   = {6},
  pages    = {3448--3450},
  year     = {2013},
  doi      = {10.1109/TIT.2013.2248414}
}

@article{BandeiraFMW:13,
  author   = {Bandeira, Afonso S. and Fickus, Matthew and
              Mixon, Dustin G. and Wong, Percy},
  title    = {The road to deterministic matrices with the restricted
              isometry property},
  journal  = {J. Fourier Anal. Appl.},
  fjournal = {Journal of Fourier Analysis and Applications},
  volume   = {19},
  number   = {6},
  pages    = {1123--1149},
  year     = {2013},
  doi      = {10.1007/s00041-013-9293-2}
}

@article{BaraniukDDW:08,
  author   = {Baraniuk, Richard and Davenport, Mark and
              DeVore, Ronald and Wakin, Michael},
  title    = {A simple proof of the restricted isometry property
              for random matrices},
  journal  = {Constr. Approx.},
  fjournal = {Constructive Approximation},
  volume   = {28},
  number   = {3},
  pages    = {253--263},
  year     = {2008},
  doi      = {10.1007/s00365-007-9003-x}
}

@article{BodmannCC:12,
  author   = {Bodmann, Bernhard G. and Cahill, Jameson and
              Casazza, Peter G.},
  title    = {Fusion frames and the restricted isometry property},
  journal  = {Numer. Funct. Anal. Optim.},
  fjournal = {Numerical Functional Analysis and Optimization},
  volume   = {33},
  number   = {7--9},
  pages    = {770--790},
  year     = {2012},
  doi      = {10.1080/01630563.2012.682135}
}

@article{BourgainDFKK:11,
  author   = {Jean Bourgain and Stephen J. Dilworth
              and Kevin Ford and Sergei V. Konyagin
              and Denka Kutzarova},
  title    = {Explicit constructions of {RIP} matrices
              and related problems},
  journal  = {Duke Math. J.},
  fjournal = {Duke Mathematical Journal},
  volume   = {159},
  number   = {1},
  pages    = {145--185},
  year     = {2011},
  doi      = {10.1215/00127094-1384809}
}

@article{CalderbankTX:15,
    AUTHOR = {Calderbank, Robert and Thompson, Andrew and Xie, Yao},
     TITLE = {On block coherence of frames},
   JOURNAL = {Appl. Comput. Harmon. Anal.},
  FJOURNAL = {Applied and Computational Harmonic Analysis. Time-Frequency
              and Time-Scale Analysis, Wavelets, Numerical Algorithms, and
              Applications},
    VOLUME = {38},
      YEAR = {2015},
    NUMBER = {1},
     PAGES = {50--71},
      ISSN = {1063-5203,1096-603X},
   MRCLASS = {94A12 (94A08)},
  MRNUMBER = {3273287},
MRREVIEWER = {Michael\ M.\ Dediu},
       DOI = {10.1016/j.acha.2014.03.003},
       URL = {https://doi.org/10.1016/j.acha.2014.03.003},
}

@article{CandesT:05,
  author   = {Cand{\`e}s, Emmanuel J. and Tao, Terence},
  title    = {Decoding by linear programming},
  journal  = {IEEE Trans. Inform. Theory},
  fjournal = {IEEE Transactions on Information Theory},
  volume   = {51},
  number   = {12},
  pages    = {4203--4215},
  year     = {2005},
  doi      = {10.1109/TIT.2005.858979}
}

@book{CeccheriniSST:10,
  author    = {Ceccherini-Silberstein, Tullio and Scarabotti, Fabio
               and Tolli, Filippo},
  title     = {Representation Theory of the Symmetric Groups:
               The {Okounkov--Vershik} Approach, Character Formulas,
               and Partition Algebras},
  series    = {Cambridge Studies in Advanced Mathematics},
  volume    = {121},
  publisher = {Cambridge University Press},
  address   = {Cambridge},
  year      = {2010},
  doi       = {10.1017/CBO9781139192361}
}

@article {EldarKB:10,
    AUTHOR = {Eldar, Yonina C. and Kuppinger, Patrick and B\"olcskei,
              Helmut},
     TITLE = {Block-sparse signals: uncertainty relations and efficient
              recovery},
   JOURNAL = {IEEE Trans. Signal Process.},
  FJOURNAL = {IEEE Transactions on Signal Processing},
    VOLUME = {58},
      YEAR = {2010},
    NUMBER = {6},
     PAGES = {3042--3054},
      ISSN = {1053-587X,1941-0476},
   MRCLASS = {94A12},
  MRNUMBER = {2730246},
       DOI = {10.1109/TSP.2010.2044837},
       URL = {https://doi.org/10.1109/TSP.2010.2044837},
}

@article{EldarM:09,
  author   = {Eldar, Yonina C. and Mishali, Moshe},
  title    = {Robust Recovery of Signals From a Structured Union of Subspaces},
  journal  = {IEEE Trans. Inform. Theory},
  fjournal = {IEEE Transactions on Information Theory},
  volume   = {55},
  number   = {11},
  pages    = {5302--5316},
  year     = {2009},
  doi      = {10.1109/TIT.2009.2030471}
}

@article{FickusGLI:25,
    AUTHOR = {Fickus, Matthew and Gomez-Leos, Enrique and Iverson, Joseph
              W.},
     TITLE = {Radon-{H}urwitz {G}rassmannian codes},
   JOURNAL = {IEEE Trans. Inform. Theory},
  FJOURNAL = {Institute of Electrical and Electronics Engineers.
              Transactions on Information Theory},
    VOLUME = {71},
      YEAR = {2025},
    NUMBER = {4},
     PAGES = {3203--3213},
      ISSN = {0018-9448,1557-9654},
   MRCLASS = {42C15 (94A12)},
  MRNUMBER = {4882466},
       DOI = {10.1109/tit.2025.3536324},
       URL = {https://doi.org/10.1109/tit.2025.3536324},
}

@unpublished{FickusIJM:24,
    author = {Fickus, Matthew and Iverson, Joseph W. and Jasper, John and Mixon, Dustin G.},
    title = {Equi-isoclinic subspaces from symmetry},
    note = {arXiv:2406.19542}
}

@book{Folland:95,
  author    = {Folland, Gerald B.},
  title     = {A Course in Abstract Harmonic Analysis},
  series    = {Studies in Advanced Mathematics},
  edition   = {First},
  publisher = {CRC Press},
  address   = {Boca Raton, FL},
  year      = {1995},
  isbn      = {0-8493-8490-7}
}

@manual{GAP,
  Author       = {{The GAP Group}},
  Title        = {{GAP} -- {G}roups, {A}lgorithms, and {P}rogramming, Version 4.15.1},
  note         = {{\url{https://www.gap-system.org}}},
  Year         = {2025},
}

@book{Humphreys:90,
  author    = {Humphreys, James E.},
  title     = {Reflection Groups and {Coxeter} Groups},
  series    = {Cambridge Studies in Advanced Mathematics},
  volume    = {29},
  publisher = {Cambridge University Press},
  address   = {Cambridge},
  year      = {1990},
  doi       = {10.1017/CBO9780511623646}
}

@misc{IversonM:ExactRIP,
  author = {Iverson, Joseph W. and Miller, Joe},
  title  = {Exact {RIP} figure},
  howpublished = {\url{https://jwiverson.github.io/exact-RIP-figure/}},
}

@unpublished{IversonO:25,
  author = {Iverson, Joseph W. and O., Kaysie Rose},
  title = {Dimension-counting bounds for equi-isoclinic subspaces},
  note = {arXiv:2511.20642}
}

@unpublished{KummerleM:26,
  author        = {K{\"u}mmerle, Christian and Mixon, Dustin G.},
  title         = {Explicit restricted isometries with
                   {$k=m^{2/3-o(1)}$}},
  note          = {arXiv:2611.14475}
}

@misc{Tao:07,
  author       = {Tao, Terence},
  title        = {Open question: deterministic {UUP} matrices},
  howpublished = {What's new},
  year         = {2007},
  note         = {Blog post, July 2, 2007},
  url          = {https://terrytao.wordpress.com/2007/07/02/open-question-deterministic-uup-matrices/}
}

@book{Tretter:08,
    AUTHOR = {Tretter, Christiane},
     TITLE = {Spectral theory of block operator matrices and applications},
 PUBLISHER = {Imperial College Press, London},
      YEAR = {2008},
     PAGES = {xxxii+264},
      ISBN = {978-1-86094-768-1; 1-86094-768-9},
   MRCLASS = {47A75 (47A12 47B50 47N20 49R05)},
  MRNUMBER = {2463978},
MRREVIEWER = {Matthias\ Langer},
       DOI = {10.1142/9781848161122},
       URL = {https://doi.org/10.1142/9781848161122},
}

@article {Tropp:04,
    AUTHOR = {Tropp, Joel A.},
     TITLE = {Greed is good: {A}lgorithmic results for sparse approximation},
   JOURNAL = {IEEE Trans. Inform. Theory},
  FJOURNAL = {Institute of Electrical and Electronics Engineers.
              Transactions on Information Theory},
    VOLUME = {50},
      YEAR = {2004},
    NUMBER = {10},
     PAGES = {2231--2242},
      ISSN = {0018-9448,1557-9654},
   MRCLASS = {94A12 (41A30 90C90)},
  MRNUMBER = {2097044},
       DOI = {10.1109/TIT.2004.834793},
       URL = {https://doi.org/10.1109/TIT.2004.834793},
}

@article{Welch:74,
  title={Lower bounds on the maximum cross correlation of signals},
  author={Welch, Lloyd},
  journal={{IEEE} Trans. Inform. Theory},
 fjournal={IEEE Transactions on Information Theory},
  volume={20},
  number={3},
  pages={397--399},
  year={1974},
  publisher={IEEE}
}

@article{WenZZLT:19,
  author   = {Wen, Jinming and Zhou, Zhengchun and Liu, Zilong
              and Lai, Ming-Jun and Tang, Xiaohu},
  title    = {Sharp sufficient conditions for stable recovery of
              block sparse signals by block orthogonal matching pursuit},
  journal  = {Appl. Comput. Harmon. Anal.},
  fjournal = {Applied and Computational Harmonic Analysis},
  volume   = {47},
  number   = {3},
  year     = {2019},
  pages    = {948--974},
  doi      = {10.1016/j.acha.2018.02.002}
}

\appendix
\section*{Appendix}

\subsection*{Proof of Proposition~\ref{prop: deltak}}
Write $A$ for the set of all $\delta \geq 0$ for which $\mathcal{W}$ has $(k,\delta)$-RIP.
Considering~\eqref{eq: delta}, $\delta \geq 0$ belongs to $A$ if and only if
\begin{equation}
\label{eq: delta abs}
\Big| \| \Phi x \|^2 - \| x \|^2 \Big| \leq \delta \| x \|^2
\end{equation}
for every block $k$-sparse vector $x$.
Also define
\[
B := \{ \rho(G_K - I) : K \subseteq [n], |K| = k\}.
\]
Our task is to prove that $\min A = \max B$.

First, we claim that for any $K \subseteq [n]$ with $|K| = k$,
\begin{equation}
\label{eq: rho GK}
\rho(G_K - I)
= \max_{\substack{y \in (\mathbb{R}^r)^K \\ y \neq 0}} 
\frac{ \Big| \| \Phi_K y \|^2 - \| y \|^2 \Big| }{\|y\|^2}.
\end{equation}
Indeed,
\[
\| \Phi_K y \|^2 - \| y \|^2
= y^\top(G_K - I) y
\qquad
\forall y \in (\mathbb{R}^r)^K,
\]
and so~\eqref{eq: rho GK} follows from a more general fact, which we also prove: for any Hermitian $H \in \mathbb{R}^{m \times m}$,
\begin{equation}
\label{eq: rho H}
\rho(H) = \max_{\substack{y \in \mathbb{R}^m \\ y \neq 0}} 
\frac{ |y^\top H y| }{\|y\|^2}.
\end{equation}
In the case where
\[
\rho(H) = \lambda_{\max}(H) \geq - \lambda_{\min}(H),
\]
Rayleigh--Ritz implies
\[
- \lambda_{\max}(H) \leq \lambda_{\min}(H) 
\leq \frac{y^\top H y}{\|y\|^2}
\leq \lambda_{\max}(H)
\qquad
\forall y \in \mathbb{R}^m, \, y \neq 0,
\]
with equality in the right-most bound for some choice of $y \neq 0$; then~\eqref{eq: rho H} follows easily.
The remaining case where $\rho(H) = - \lambda_{\min}(H) \geq \lambda_{\max}(H)$ is similar.
This proves the claim.

To see $\max B \leq \min A$ (i.e., each element of $A$ is an upper bound for $B$),
select any $\delta \geq 0$ in $A$ and any $K \subseteq [n]$ with $|K| = k$.
Next, pick nonzero $y \in (\mathbb{R}^r)^K$ that achieves the maximum in~\eqref{eq: rho GK}, and define $x \in (\mathbb{R}^r)^n$ to be the block $k$-sparse vector with blocks
\begin{equation}
\label{eq: xi yi}
x_i
= \begin{cases}
y_i & \text{if }i \in K, \\
0 & \text{else}
\end{cases}
\qquad
\forall
i \in [n].
\end{equation}
Then $\Phi x = \Phi_K y$ and $\| x \|^2 = \| y \|^2 \neq 0$.
Applying~\eqref{eq: delta abs}, we find
\[
\delta
\geq \frac{ \Big| \| \Phi x \|^2 - \| x \|^2 \Bigr| }{\|x\|^2}
= \frac{ \Big| \| \Phi_K y \|^2 - \| y \|^2 \Big| }{\|y\|^2}
= \rho(G_K - I),
\]
as desired.

To prove $\max B \geq \min A$, it suffices to show
$\max B$ belongs to $A$.
Indeed, select any block $k$-sparse vector $x \in (\mathbb{R}^r)^n$.
We show~\eqref{eq: delta abs} is satisfied by $\delta = \max B$.
Here, we may assume $x \neq 0$.
By block sparsity, there exists some $K \subseteq [n]$ with $|K| = k$ and some $y \in (\mathbb{R}^r)^K$ such that~\eqref{eq: xi yi} holds.
As above, $\Phi_K y = \Phi x$ and $\| y \|^2 = \| x \|^2 \neq 0$, so
\[
\frac{ \Big| \| \Phi x \|^2 - \| x \|^2 \Bigr| }{\|x\|^2}
= \frac{ \Big| \| \Phi_K y \|^2 - \| y \|^2 \Big| }{\|y\|^2}
\leq \rho(G_K - I)
\leq \max B = \delta,
\]
where the first inequality applies~\eqref{eq: rho GK}.
This completes the proof.

\subsection*{Proof of Proposition~\ref{prop: RIP coherence}}
Let $\Phi_1,\ldots,\Phi_n \in \mathbb{R}^{d\times r}$ be isometries corresponding to $\mathcal{W}$, and let $G = \big[ \Phi_i^\top \Phi_j \big]_{i,j=1}^n$ be the resulting fusion Gram matrix.
By Proposition~\ref{prop: deltak},
\[
\delta_2(\mathcal{W})
= \max_{i \neq j} \rho(G_{\{i,j\}} - I),
\]
so it suffices to show $\rho(G_{\{i,j\}} - I) = \big\| \Phi_i^\top \Phi_j \big\|_{\text{op}}$.
We may assume that $i < j$, in which case,
\[
G_{\{i,j\}} - I
= \left[ \begin{array}{cc} 
0 & \Phi_i^\top \Phi_j \\ 
\Phi_j^\top \Phi_i & 0
\end{array} \right].
\]
The proposition now follows from the fact that, for any $A \in \mathbb{R}^{r \times r}$, the eigenvalues of $\left[ \begin{smallmatrix*} 0 & A \\ A^\top & 0 \end{smallmatrix*} \right]$ are the singular values of $A$ together with their opposites.
Indeed, choose a singular value decomposition $A = U \Sigma V^\top$ with
\[
U = \left[ \begin{array}{ccc} u_1 & \cdots & u_r \end{array} \right],
\qquad
\Sigma = \left[ \begin{smallmatrix*} 
\sigma_1 & & \\
& \ddots & \\
&& \sigma_r
\end{smallmatrix*} \right],
\qquad
V = \left[ \begin{array}{ccc} v_1 & \cdots & v_r \end{array} \right].
\]
Then for any $j \in [r]$ and $\varepsilon \in \{ \pm 1 \}$, it holds that
\[
\left[ \begin{smallmatrix*} 0 & A \\ A^\top & 0 \end{smallmatrix*} \right]
\left[ \begin{smallmatrix*}[r] u_j \\ \varepsilon v_j \end{smallmatrix*}\right]
= \left[ \begin{smallmatrix*} 0 & U \Sigma V^\top \\ V \Sigma U^\top & 0 \end{smallmatrix*} \right]
\left[ \begin{smallmatrix*}[r] u_j \\ \varepsilon v_j \end{smallmatrix*} \right]
= \left[ \begin{smallmatrix*}[r] \varepsilon \sigma_j u_j \\ \sigma_j v_j \end{smallmatrix*} \right]
= \varepsilon \sigma_j \left[ \begin{smallmatrix*}[r] u_j \\ \varepsilon v_j \end{smallmatrix*} \right].
\]
This gives an orthogonal basis of $(\mathbb{R}^{r})^2$ that diagonalizes $\left[ \begin{smallmatrix*} 0 & A \\ A^\top & 0 \end{smallmatrix*} \right]$ with the claimed eigenvalues.

\end{document}